\documentclass[letterpaper]{article} 
\usepackage{aaai2027}  
\usepackage[hyphens]{url}  
\usepackage{graphicx} 
\usepackage{natbib}  
\usepackage{caption} 
\usepackage{algorithm}
\usepackage{algorithmic}

\usepackage{booktabs}

\usepackage{multirow}
\usepackage{amssymb}

\title{LAST: Towards Unifying Voice Conversion and Speaker Anonymization\\ Across Languages}
\author{
    Yudong Li\textsuperscript{\rm 1}, Junwen Qiu\textsuperscript{\rm 1}, Yingda Shen\textsuperscript{\rm 1}, Ruixiang Hang\textsuperscript{\rm 2}, Ruihai Jing\textsuperscript{\rm 2}, Zhizheng Wu\textsuperscript{\rm 1}\corresponding
}
\affiliations{
    \textsuperscript{\rm 1}The Chinese University of Hong Kong, Shenzhen\\
    \textsuperscript{\rm 2}Shenzhen Transsion Holdings Co., Ltd.\\
    yudongli1@link.cuhk.edu.cn, wuzhizheng@cuhk.edu.cn
}

\begin{document}

\maketitle

\begin{abstract}
Speaker Anonymization (SA) and Voice Conversion (VC) are closely related forms of speaker-identity manipulation with distinct goals: SA makes speech unlinkable to the source speaker, whereas VC converts speech toward a target identity. This distinction matters in practice: although many SA methods are developed by adapting VC systems, a VC model with strong target-speaker similarity can still preserve source-speaker cues and thus provide weak anonymization under attack. To suppress such cues, SA often relies on strong identity-disrupting operations, which may remove linguistic information and overfit models to training languages. Recent work further transfers such anonymization-based mechanisms to VC for reducing source-speaker leakage. However, we find that naively incorporating anonymization into VC introduces a similar overfitting to training languages. These observations reveal a fundamental tension: effective speaker-identity suppression is needed to reduce leakage, yet existing ways of imposing it can compromise generalization to unseen languages. To address this tension, we propose LAST (Language-Agnostic Speaker Transformation), which reformulates SA and VC as a self-supervised speaker-transformation problem. LAST incorporates source-dissimilar transformations into a self-supervised reconstruction objective, encouraging the model to manipulate speaker identity without entangling speaker transformation with language-specific patterns. This formulation exploits the complementary roles of SA and VC, reducing source-speaker leakage while preserving intelligibility on languages absent from training. Experiments across multiple generative paradigms and self-supervised speech representations show that LAST improves both VC and SA while maintaining strong generalization to unseen languages.
\end{abstract}

\begin{links}
    \link{Project page}{https://amphionteam.github.io/LAST}
\end{links}

\section{Introduction}
Speaker identity manipulation aims to modify who appears to be speaking while preserving non-speaker information in speech. In this paper, we use \emph{speaker transformation} to denote a unified formulation of Voice Conversion (VC) and Speaker Anonymization (SA), two representative tasks in speaker-identity manipulation. VC aims to convert the voice of a source utterance toward a specified target speaker while preserving linguistic content~\cite{sisman2020overview}, and has broad applications in personalized speech generation~\cite{wang2020end}, dubbing~\cite{gan2022iqdubbing}, and speech editing~\cite{tan2021editspeech}. SA, in contrast, aims to make speech unlinkable to the source speaker while retaining downstream utility~\cite{panariello2024voiceprivacy}, and is increasingly important for privacy-preserving speech processing. Although their goals differ, both tasks require modifying speaker-related information while preserving non-speaker attributes of speech.

This close relationship has shaped the design of existing SA systems. Many modern SA methods are developed by adapting VC systems: they extract or disentangle content representations from source speech, replace or perturb speaker representations, and synthesize speech with a transformed identity~\cite{panariello2024voiceprivacy}. However, VC and SA are not interchangeable. VC is usually optimized for target-speaker similarity, but sounding similar to a target speaker does not guarantee that the output is unlinkable to the source speaker. Residual source-speaker cues may remain in converted speech and be exploited by automatic speaker verification (ASV) attackers, leading to weak anonymization even when conversion quality is high~\cite{franzreb2025private}.

\begin{table}[t]
\centering
\small
\begin{tabular}{llcc}
\toprule
System & Lang. & WER-en (\%)$\downarrow$ & WER-zh (\%)$\downarrow$ \\
\midrule
NAC     & en     & 9.44  & 124.60 \\
ML      & multi. & 8.33  & 42.19  \\
LSCodec & en     & 9.00  & 16.18  \\
MeanVC  & zh     & 19.42 & 3.87   \\
\bottomrule
\end{tabular}
\caption{WER on the English and Chinese test sets of SEED-TTS-Eval~\cite{anastassiou2024seed}. NAC~\cite{panariello2024speaker} and ML~\cite{meyer2024probing} perform SA; LSCodec~\cite{guo2025lscodec} and MeanVC~\cite{ma2026meanvc} perform VC. Lang.\ denotes language coverage; ML covers multiple languages including English but not Chinese. Each system degrades sharply on languages beyond its coverage.}
\label{tab:motivation}
\end{table}

To suppress such residual cues, SA methods often introduce strong identity-disrupting operations. These operations can improve anonymization, but they may also remove information useful for preserving speech utility under distribution shift, since speaker and content information are not perfectly separable in learned speech representations. This issue becomes especially severe on languages absent from training. As Table~\ref{tab:motivation} shows, an SA system designed for English suffers a near-complete loss of linguistic content on Chinese, and broader language coverage softens the failure without resolving it; the systems used for VC degrade less severely under the same shift, but still markedly. Thus, the challenge is not merely to anonymize speech in the training domain, but to suppress speaker identity in a way that remains compatible with language-generalizable speech modeling.

Recent work further shows that anonymization mechanisms can help VC reduce source-speaker leakage~\cite{li2026zero}. This suggests that SA is not only a privacy-oriented task, but can also provide useful regularization for conversion. However, we find that naively incorporating anonymization into VC, especially through paired supervised training, can overfit the learned transformation to training languages. These observations reveal a fundamental tension in speaker transformation: speaker-identity suppression is needed to reduce leakage, yet existing ways of imposing it compromise generalization to languages unseen during training.

To address this tension, we propose LAST, Language-Agnostic Speaker Transformation. Rather than treating VC and SA as separate tasks, LAST reformulates them as a unified speaker-transformation problem. The key idea is to incorporate source-dissimilar transformations into a reconstruction objective. By learning to recover speech from source-dissimilar renditions, the model is encouraged to perform speaker transformation without binding identity manipulation to language-specific patterns. This formulation allows VC and SA to play complementary roles: SA provides strong pressure to suppress source-speaker leakage, while VC constrains the transformation to preserve recoverable linguistic content, preventing the model from anonymizing by discarding information needed for utility under language shift.

Our main contributions are summarized as follows:
\begin{itemize}
    \item We unify VC and SA under the proposed \emph{speaker transformation} formulation, enabling the two tasks to be jointly learned and to exploit their synergy: SA helps suppress source-speaker leakage, while VC constrains the transformation to preserve useful speech information.
    \item We propose LAST, a language-agnostic self-supervised framework that incorporates source-dissimilar transformations into a reconstruction objective, enabling robust speaker transformation that generalizes well to languages unseen during training.
    \item We demonstrate the effectiveness and generality of LAST across in-domain and unseen-language conditions, different generative paradigms, and diverse self-supervised speech representations, achieving strong performance in both conversion and anonymization.
\end{itemize}

\section{Related Work}
\subsection{Voice Conversion}
Existing deep-learning-based VC methods fall into three families, and many systems combine elements of more than one. The first constructs information bottlenecks to disentangle speaker timbre from linguistic content, with VQ~\cite{zhangvevo, zhang2025vevo2, du2024cosyvoice, guo2025lscodec} and FSQ~\cite{du2025cosyvoice} as common implementations; such bottlenecks remove desired linguistic information along with speaker cues, limiting generalization to unseen languages. The second alters the input voice and trains the model to recover the original speech conditioned on the original speaker representation, using signal processing in LSCodec~\cite{guo2025lscodec}, external VC in Seed-VC~\cite{liu2024zero}, pseudo-parallel speech synthesis in MimicLM~\cite{feng2026mimiclm}, off-the-shelf speaker anonymization in Zero-VC~\cite{li2026zero}, or self-synthesis in SelfVC~\cite{neekhara2024selfvc}. Among these, LSCodec, Seed-VC, and MimicLM do not consider the trade-off between utility preservation and source-speaker leakage, while Zero-VC accounts for it but relies on paired supervised training that can overfit to the training language distribution. SelfVC avoids offline pairs by resynthesizing with a randomly sampled speaker, yet it suppresses source timbre only partially, does not guard against accumulating artifacts, and leaves anonymization unaddressed. The third removes speaker identity from intermediate representations through normalizing flows~\cite{qin2023openvoice} or gradient reversal~\cite{ju2024naturalspeech}. Since this can be seen as implicitly performing speaker anonymization, we term it de-identification to distinguish it from the SA task. These methods tend to suffer from training instability, while implicit anonymization remains sub-optimal compared to explicit joint optimization. Alongside these disentanglement strategies, cross-lingual VC also employs cycle-consistency and linguistic losses to preserve content and reduce foreign accents~\cite{zhou2021cross, zhou2023optimization}, though such methods focus on conversion alone. LAST, in contrast, jointly optimizes SA and VC and maintains robust performance on unseen languages.

\subsection{Speaker Anonymization}
Existing SA methods mainly build upon cascaded ASR-TTS systems or VC systems. Cascaded approaches~\cite{meyer2023prosody, meyer2024probing} transcribe speech and resynthesize it with a different identity, anonymizing strongly but discarding paralinguistic attributes, and have largely given way to VC-based methods, which achieve competitive anonymization with better utility preservation. Directly applying VC to SA, however, still requires additional design, which generally addresses two aspects. The first suppresses speaker information in content representations via VQ~\cite{panariello2024speaker, yao2025musa, yao2025easy} or k-means quantization~\cite{tang2025sef, franzreb2025private}, sometimes guided by semantic distillation~\cite{zhang2024speechtokenizer}; k-means soft labels~\cite{miao2022analyzing, zhang2025mitigating, van2022comparison} instead retain more linguistic information and generalize better to unseen languages, though anonymization can be weaker. LAST preserves this generalization advantage while strengthening anonymization. The second concerns speaker embedding selection: common strategies select dissimilar speakers from a pool and average their embeddings~\cite{tomashenko2024voiceprivacy}, or train a GAN to generate pseudo embeddings without a fixed pool~\cite{meyer2023prosody, liu2026idmap}. OHNN~\cite{miao2023speaker} further removes the need for a separate GAN by using Householder reflection~\cite{householder1958unitary} to produce orthogonal pseudo embeddings while preserving the embedding distribution. Building on such distribution-preserving transformations, we find that models benefit from stronger identity suppression during training, whereas anonymization inference favors near-perpendicular transformations, which are harder for attackers to invert. LAST leverages these complementary properties, applying customized transformation strategies for training and inference within a unified framework.

\begin{figure*}[t]
\centering
\includegraphics[width=2.0\columnwidth]{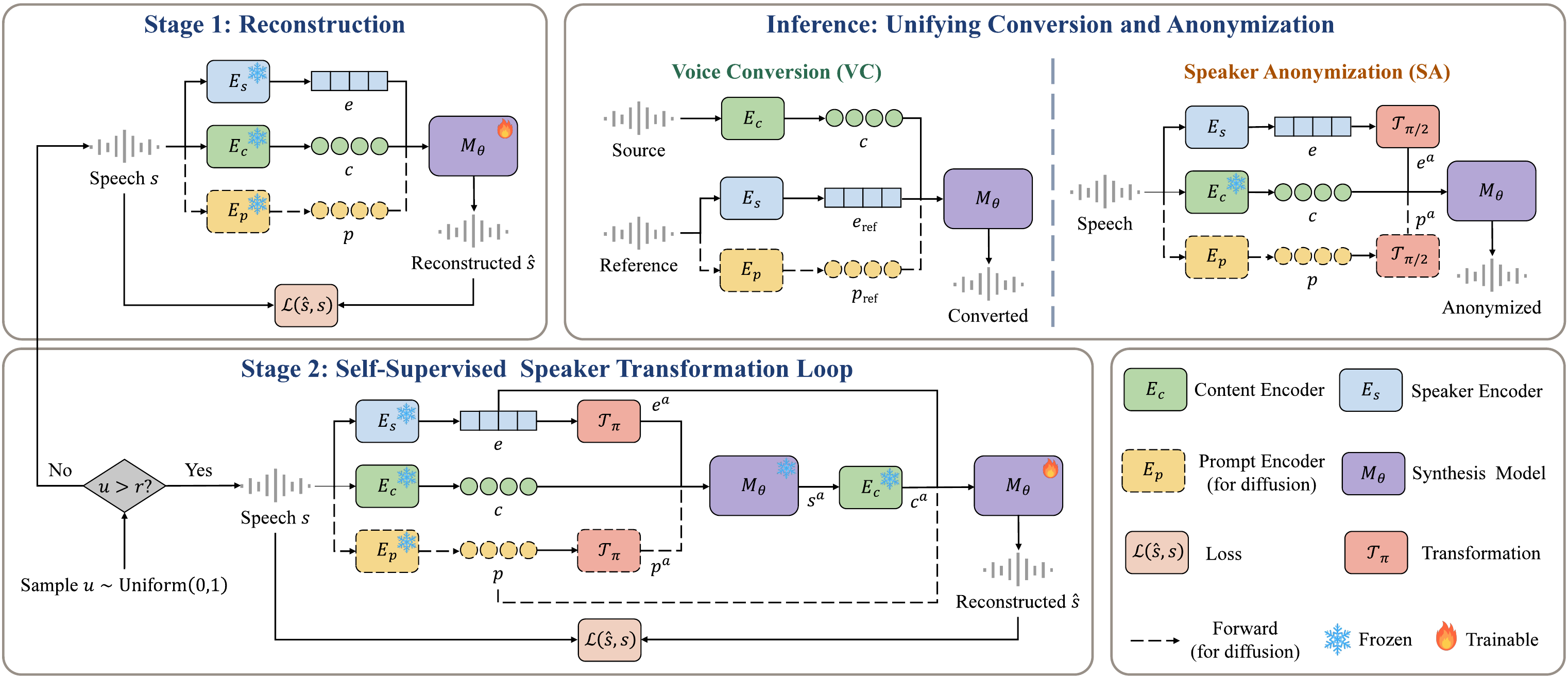}
\caption{Overview of LAST. Stage 1 pretrains $M_\theta$ by reconstruction. Stage 2 trains it through the self-supervised speaker transformation loop: $\mathcal{T}_\pi$ reflects speaker representations away from the source, $M_\theta$ synthesizes a source-dissimilar rendition, and the recovery objective reconstructs the original speech from it. At inference, the same model performs conversion using reference speaker conditions and anonymization by rotating the input speaker representations with $\mathcal{T}_{\pi/2}$.}
\label{fig:method}
\end{figure*}

\section{Method}
As Figure~\ref{fig:method} illustrates, LAST first pretrains the synthesis model by reconstruction, and then trains it through a self-supervised speaker transformation loop, in which a distribution-preserving transformation of speaker representations drives the model to manipulate speaker identity; at inference, a single trained model performs both conversion and anonymization. This section first formalizes the synthesis models, and then details the training scheme, the transformation, and the unified inference in turn.
\subsection{Problem Formulation}

Given speech $s$, a content encoder $E_c$ (a self-supervised model such as HuBERT~\cite{hsu2021hubert}) extracts content features $c = E_c(s)$, and a speaker encoder $E_s$ (an ASV model such as ECAPA-TDNN~\cite{desplanques2020ecapa}) extracts speaker embeddings $e = E_s(s)$.

We consider two generative paradigms for the synthesis model $M_\theta$. In GAN-based synthesis~\cite{goodfellow2020generative}, the model generates speech as
\begin{equation}
\hat{s} = M_\theta(c, e).
\label{eq:gan}
\end{equation}
In diffusion-based synthesis~\cite{ho2020denoising}, the model additionally conditions on a timbre prompt $p = E_p(s)$ with fine-grained speaker details for in-context learning:
\begin{equation}
\hat{s} = M_\theta(c, e, p).
\label{eq:diff}
\end{equation}
Each paradigm is trained with its own objective, which we write uniformly as $\mathcal{L}(\hat{s}, s)$, where $\hat{s}$ is the model output and $s$ is the ground truth speech. Concrete loss formulations and model architectures are given in the Appendix.

\subsection{Self-Supervised Speaker Transformation}

LAST trains the synthesis model to recover speech from a source-dissimilar rendition of itself, proceeding in two stages. The first stage pretrains $M_\theta$ by reconstruction:
\begin{equation}
\min_\theta \; \mathcal{L}\big(M_\theta(c, e),\, s\big) \quad \mathrm{or} \quad \min_\theta \; \mathcal{L}\big(M_\theta(c, e, p),\, s\big),
\label{eq:stage1}
\end{equation}
for GAN-based and diffusion-based paradigms, respectively, where the content features, speaker conditions, and target all come from the same utterance $s$.

The second stage (Algorithm~\ref{alg:last}) trains the model through a self-supervised speaker transformation loop. From $s$, we extract $c = E_c(s)$, $e = E_s(s)$, and (for diffusion) $p = E_p(s)$. Each training step then applies two operations in sequence: self-anonymization and recovery.

Self-anonymization generates speech whose speaker identity departs from the source. The speaker embedding is transformed as $e^a = \mathcal{T}(e)$, where $\mathcal{T}$ pushes the embedding away from the source identity and is specified in the next subsection; for diffusion-based models, the prompt is transformed likewise into $p^a$. The model then synthesizes
\begin{equation}
s^a = M_\theta(c, e^a) \quad \mathrm{or} \quad s^a = M_\theta(c, e^a, p^a).
\label{eq:self_anon}
\end{equation}

Recovery reconstructs the original speech from this rendition. Content features are re-extracted as $c^a = E_c(s^a)$, and the model is optimized to reconstruct $s$ conditioned on the original speaker representations:
\begin{equation}
\min_\theta \, \mathcal{L}\big(M_\theta(c^a, e),\, s\big) \;\mathrm{or}\; \min_\theta \, \mathcal{L}\big(M_\theta(c^a, e, p),\, s\big).
\label{eq:recover}
\end{equation}

Only recovery contributes gradients; self-anonymization runs without gradient computation. This detachment is justified: the quality of self-anonymization rests on how well $M_\theta$ responds to speaker conditioning, which is precisely the capability the recovery objective strengthens, so the two operations improve together throughout training. Since the recovery target is always real speech, $M_\theta$ also continues to model the distribution of natural audio.

Together, the two operations impose complementary pressures: self-anonymization pushes the model to suppress source-speaker cues, while recovery requires the linguistic content of the anonymized speech to remain intact, preventing anonymization through information destruction. Moreover, the supervision for identity manipulation comes from a transformation in the speaker representation space rather than from matching paired recordings, so it is agnostic to what is being said and does not bind the learned transformation to the phonetic patterns of the training languages.

One risk remains: since self-anonymization uses $M_\theta$ to generate audio, features extracted from this audio may carry model-specific artifacts that accumulate over training. To counter this, we interleave plain reconstruction steps: with mixing probability $r$, a training step reverts to Eq.~(\ref{eq:stage1}), keeping the content features grounded in real speech.

Since self-anonymization requires synthesizing an intermediate rendition at every training step, we also examine its cost. The overhead is modest: each inference step costs about 10--15\% of a standard training iteration, GAN-based models synthesize in a single step, and diffusion-based models need fewer than five steps to perform on par with a 25-step schedule, with even one step providing substantial improvement.

\begin{algorithm}[tb]
\caption{One step of the self-supervised speaker transformation loop. Bracketed terms apply to diffusion models.}
\label{alg:last}
\textbf{Input}: Speech $s$, mixing probability $r$
\renewcommand{\algorithmiccomment}[1]{\hfill$\triangleright$~#1}
\begin{algorithmic}[1]
\STATE $c \leftarrow E_c(s)$, \enspace $e \leftarrow E_s(s)$ \ [\,$p \leftarrow E_p(s)$\,]
\STATE Sample $u \sim \mathrm{Uniform}(0, 1)$
\IF{$u > r$}
    \STATE $e^a \leftarrow 2\mu_e - e$ \ [\,$p^a_t \leftarrow 2\mu_p - p_t$\,] \COMMENT{Eq.~(\ref{eq:simplified}) [\,Eq.~(\ref{eq:prompt})\,]}
    \STATE $s^a \leftarrow \mathrm{stopgrad}\big(M_\theta(c, e^a\,[, p^a])\big)$ \COMMENT{self-anonymize}
    \STATE $c^a \leftarrow E_c(s^a)$
    \STATE $\hat{s} \leftarrow M_\theta(c^a, e\,[, p])$ \COMMENT{recover}
\ELSE
    \STATE $\hat{s} \leftarrow M_\theta(c, e\,[, p])$ \COMMENT{Eq.~(\ref{eq:stage1})}
\ENDIF
\STATE Update $\theta$ via $\nabla_\theta \mathcal{L}(\hat{s}, s)$
\STATE Update $\mu_e$ [and $\mu_p$] via EMA
\end{algorithmic}
\end{algorithm}

\subsection{Distribution-Preserving Speaker Transformation}

The training loop places two requirements on $\mathcal{T}$. The transformed condition should retain as little source identity as possible, since recovery pressures the model to manipulate speaker identity only when the intermediate speech sounds unlike the source. It must also stay within the distribution of natural speaker representations; a condition outside this distribution degrades the intermediate speech and in turn destabilizes recovery. We satisfy both requirements with a rotation in a normalized representation space, which preserves the distribution while exposing the distance from the source as a controllable angle.

We assume that the speaker embedding $e$ follows a multivariate Gaussian distribution $e \sim \mathcal{N}(\mu, \Sigma)$, where $\mu$ and $\Sigma$ denote the mean and covariance of the distribution, and $\Sigma = L^{-1}(L^{-1})^\top$ with $L$ being the corresponding whitening matrix. This assumption is supported by the observation that common speaker embeddings such as ECAPA-TDNN can be effectively modeled by PLDA with Gaussian distributions~\cite{wang2022scoring}.

The transformation normalizes $e$ to a standard Gaussian, applies an orthogonal rotation matrix $W_\alpha$ with angle $\alpha$, and projects the result back to the original embedding space:
\begin{equation}
e^a = \mathcal{T}_\alpha(e) = L^{-1} W_\alpha L(e - \mu) + \mu.
\label{eq:transform}
\end{equation}
By construction $L(e - \mu) \sim \mathcal{N}(0, I)$, and the orthogonality of $W_\alpha$ preserves this standardized distribution; the inverse mapping $L^{-1}(\cdot) + \mu$ then projects the rotated vector back to the original embedding space, guaranteeing $e^a \sim \mathcal{N}(\mu, \Sigma)$. Meanwhile, $\alpha$ controls the degree of identity suppression, with larger $\alpha$ producing embeddings further from $e$.

The remaining design choice is the angle $\alpha$. OHNN~\cite{miao2023speaker} leaves this angle uncontrolled: its rotation matrix is either randomly initialized and frozen or trained, and we observe that both variants end up rotating embeddings by roughly $\pi/2$, as expected since random high-dimensional vectors are nearly perpendicular to each other. Such near-perpendicular rotations suit anonymization, where the result should be hard to trace back to the source. The training transformation in LAST serves a different purpose, suppressing source timbre rather than resisting attackers, and we find that suppression keeps strengthening as $\alpha$ grows toward $\pi$, with model performance improving accordingly. We therefore instantiate $\mathcal{T} = \mathcal{T}_\pi$, where $W_\pi$ reduces to $-I$ and yields the embedding maximally distant from $e$ within the distribution.

In practice, $\mathcal{T}_\pi$ requires only $\mu$: since $L^{-1}(-I)L = -I$ holds for any covariance $\Sigma$, Eq.~(\ref{eq:transform}) simplifies to:
\begin{equation}
e^a = 2\mu_e - e,
\label{eq:simplified}
\end{equation}
where $\mu_e$ estimates $\mu$ via exponential moving average (EMA) during training, eliminating the need for dataset-level statistics. For other angles ($\alpha \neq \pi$), we empirically set $\Sigma = I$, which works well as normalization layers tend to regularize representations toward near-isotropic distributions~\cite{ba2016layer, ioffe2015batch}.

For diffusion-based models, the timbre prompt also carries speaker identity and must be transformed accordingly. The conventional mel-spectrogram prompt does not suit this purpose: manipulating a spectrogram in the normalized space destroys its spectral structure, yielding acoustically implausible prompts. We therefore implement $E_p$ with the sixth-layer output of WavLM-Large~\cite{chen2022wavlm}, which encodes rich speaker information~\cite{yang2021superb}. In our experiments, this substitution alone, prior to self-anonymization training, yields comparable or improved synthesis quality, showing that in-context learning is unaffected; as a learned representation, the feature further admits the same reflection as the speaker embedding, making the prompt compatible with self-anonymization training. Since $p$ is a frame-level sequence while the mean is a global statistic, the transformation applies independently at each time step:
\begin{equation}
p^a_t = 2\mu_p - p_t, \quad t = 1, \ldots, T,
\label{eq:prompt}
\end{equation}
where $p_t$ is the prompt vector at frame $t$, and $\mu_p$ is an EMA estimate of the frame-level mean.

\subsection{Unifying Conversion and Anonymization}

At inference time, the same trained model supports both VC and SA. For VC, content features are extracted from the source speech, while the speaker conditions come from reference speech $s_\mathrm{ref}$ of the target speaker: $e_\mathrm{ref} = E_s(s_\mathrm{ref})$, and diffusion-based models additionally use $p_\mathrm{ref} = E_p(s_\mathrm{ref})$. For SA, we apply $\mathcal{T}_{\pi/2}$ rather than the $\mathcal{T}_\pi$ used during training. While $\mathcal{T}_\pi$ best suppresses source timbre during training, it can be trivially inverted given access to $\mu$, whereas $\pi/2$-rotated representations are far harder to trace back.

\section{Experiments}

\subsection{Experimental Setup}
We evaluate LAST on both VC and SA. We instantiate LAST under both the GAN-based and diffusion-based paradigms, using the latter by default unless otherwise specified. All LAST models in the main text are trained only on the English subset of Emilia~\cite{he2024emilia}, so every non-English result reflects generalization to unseen languages; implementation details, together with results of training on data beyond English, are provided in the Appendix.

For VC, the primary benchmark is SEED-TTS-Eval~\cite{anastassiou2024seed}, whose test sets are in English (en) and Chinese (zh), and we follow its official evaluation protocol. To assess generalization beyond these two languages, we build a multilingual test set covering German (de), Spanish (es), French (fr), Italian (it), Japanese (ja), Korean (ko), and Russian (ru); construction details are given in the Appendix, together with the composition of SEED-TTS-Eval.

We measure intelligibility by word error rate (WER), computed with Paraformer~\cite{gao2023funasr} for Chinese and Whisper-large-v3~\cite{radford2023robust} for all other languages. Speaker similarity is computed with a WavLM-based model finetuned for speaker verification~\cite{chen2022large}, from which we derive the similarity to the reference speaker (SS-R) and to the source speaker (SS-S); the former reflects conversion accuracy, while the latter quantifies source-speaker leakage. On the multilingual test set, we additionally report similarity computed with ERes2Net~\cite{chen2023enhanced} to rule out metric-specific bias. We conduct subjective listening tests on SEED-TTS-Eval and report mean opinion scores for speaker similarity (SMOS) and naturalness (NMOS); details are given in the Appendix.

For SA, we follow the VoicePrivacy Challenge 2024 (VPC 2024) protocol~\cite{tomashenko2024voiceprivacy} and report the equal error rate (EER) against the semi-informed attacker and the WER of anonymized speech; details are in the Appendix,\footnote{We adopt VPC 2024 as our primary SA benchmark because the evaluation suite of VPC 2026~\cite{miao2026voiceprivacy} was still being updated at the time of writing.} where we also report speech emotion recognition results, as emotion preservation is not a design objective of LAST.

Note that lower is better for WER and SS-S, and higher for SS-R, SMOS, and NMOS, as marked by arrows in table headers; EER is better when closer to 50\%, the chance level of the attacker, and we leave it unmarked.

\begin{table*}[t]
\centering
\small
\begin{tabular}{l cccc cccc}
\toprule
& \multicolumn{4}{c}{en} & \multicolumn{4}{c}{zh} \\
\cmidrule(lr){2-5} \cmidrule(lr){6-9}
System & WER (\%)$\downarrow$ & SS-R$\uparrow$ & SMOS$\uparrow$ & NMOS$\uparrow$ & WER (\%)$\downarrow$ & SS-R$\uparrow$ & SMOS$\uparrow$ & NMOS$\uparrow$ \\
\midrule
Seed-VC     & \underline{2.84} & 0.566 & 4.10$\pm$0.12 & \underline{4.18}$\pm$0.13 & \underline{2.39} & 0.738 & \underline{4.18}$\pm$0.12 & \textbf{4.26}$\pm$0.12 \\
CosyVoice 3 & 3.20 & 0.569 & 4.14$\pm$0.15 & \textbf{4.22}$\pm$0.14 & \textbf{2.10} & \underline{0.756} & \textbf{4.21}$\pm$0.16 & \underline{4.23}$\pm$0.13 \\
Vevo2-FM    & 9.10 & \underline{0.644} & \underline{4.18}$\pm$0.19 & 4.10$\pm$0.17 & 7.12 & 0.727 & 4.02$\pm$0.16 & 4.09$\pm$0.15 \\
\midrule
LAST (HuBERT-Large) & \textbf{2.50} & \textbf{0.669} & \textbf{4.20}$\pm$0.14 & 4.17$\pm$0.13 & 2.94 & \textbf{0.776} & 4.09$\pm$0.18 & 4.08$\pm$0.15 \\
\bottomrule
\end{tabular}
\caption{Comparison with state-of-the-art VC systems on SEED-TTS-Eval, following its official evaluation protocol. All baselines are trained on both languages, whereas Chinese is unseen for LAST. SMOS and NMOS are reported with 95\% confidence intervals. Bold marks the best result and underline the second best.}
\label{tab:sota_vc}
\end{table*}

\begin{table*}[t]
\centering
\small
\begin{tabular}{ll cccccccc}
\toprule
System & Metric & de & es & fr & it & ja & ko & ru & Avg \\
\midrule
\multirow{3}{*}{Seed-VC}     & WER (\%)$\downarrow$            & 6.12 & 6.40 & 11.08 & 8.34 & \underline{7.71} & 7.78 & 6.70 & 7.73 \\
                             & SS-R$\uparrow$             & 0.624 & 0.610 & 0.600 & 0.614 & \underline{0.671} & \underline{0.713} & 0.670 & 0.643 \\
                             & SS-R$^\dagger$$\uparrow$   & \underline{0.718} & 0.694 & 0.676 & 0.699 & \underline{0.718} & \underline{0.758} & 0.725 & 0.713 \\
\midrule
\multirow{3}{*}{CosyVoice 3} & WER (\%)$\downarrow$            & \underline{4.97} & \underline{4.88} & \textbf{5.51} & \underline{6.19} & 7.88 & \underline{6.19} & \underline{6.69} & \underline{6.04} \\
                             & SS-R$\uparrow$             & \underline{0.627} & \underline{0.623} & \underline{0.620} & \underline{0.633} & 0.666 & 0.706 & \underline{0.689} & \underline{0.652} \\
                             & SS-R$^\dagger$$\uparrow$   & 0.713 & \underline{0.704} & \underline{0.696} & \underline{0.715} & 0.711 & 0.751 & \underline{0.728} & \underline{0.717} \\
\midrule
\multirow{3}{*}{LAST (HuBERT-Large)}        & WER (\%)$\downarrow$            & \textbf{4.53} & \textbf{3.30} & \underline{5.64} & \textbf{3.58} & \textbf{6.85} & \textbf{5.79} & \textbf{5.13} & \textbf{4.97} \\
                             & SS-R$\uparrow$             & \textbf{0.725} & \textbf{0.707} & \textbf{0.712} & \textbf{0.718} & \textbf{0.729} & \textbf{0.772} & \textbf{0.755} & \textbf{0.731} \\
                             & SS-R$^\dagger$$\uparrow$   & \textbf{0.760} & \textbf{0.738} & \textbf{0.733} & \textbf{0.755} & \textbf{0.739} & \textbf{0.776} & \textbf{0.765} & \textbf{0.752} \\
\bottomrule
\end{tabular}
\caption{Comparison with state-of-the-art VC systems on the multilingual test set. SS-R is computed with the WavLM-based verification model and SS-R$^\dagger$ with ERes2Net. All test languages are unseen for LAST; CosyVoice 3 covers all of them in training, while Seed-VC covers de, fr, ja, and ko. Bold marks the best result and underline the second best.}
\label{tab:multilingual}
\end{table*}
\subsection{Comparison with State-of-the-Art Systems}

Table~\ref{tab:sota_vc} compares LAST with state-of-the-art VC systems on SEED-TTS-Eval, including CosyVoice 3~\cite{du2025cosyvoice}, Vevo2-FM (the flow-matching model of Vevo2~\cite{zhang2025vevo2}), and Seed-VC~\cite{liu2024zero}. All baselines include both English and Chinese in training, whereas Chinese is unseen for LAST. Despite this asymmetry, LAST attains the highest SS-R on both languages. On English, it further achieves the lowest WER and the highest SMOS, with NMOS within 0.05 of the best system; on the seen language, LAST thus performs on par with or better than the state of the art. On Chinese, its WER stays within one point of the best baseline, so intelligibility carries over to the unseen language---precisely the generalization LAST is designed for. Its Chinese SMOS and NMOS trail the best baseline by 0.12 and 0.18 on the five-point scale, respectively. We attribute this gap to a mild non-native accent rather than to synthesis artifacts: consistent with the low WER, the converted speech remains fluent and accurate, but carries English-influenced pronunciation, an expected imprint of English-only training.

Table~\ref{tab:multilingual} extends the comparison to the seven additional languages, where the training coverage is even more asymmetric: CosyVoice~3 covers all seven languages in training, and Seed-VC covers German, French, Japanese, and Korean while inheriting exposure to all seven through its Whisper-small content encoder~\cite{radford2023robust}, whereas neither LAST nor its content encoder has seen any of them.\footnote{Vevo2-FM largely fails on this test set, with WER ranging from 43.67\% to 109.49\% (see the Appendix).} LAST nonetheless achieves the lowest WER on six of the seven languages, the lowest average WER, and the highest SS-R on every language under both verification models, demonstrating its strong generalization to unseen languages.

For anonymization, Table~\ref{tab:vpc} reports EER and WER on VPC 2024 against two recent SA systems, ECSA~\cite{lin2026ecsa} and EASY~\cite{yao2025easy}. We report the GAN-based instantiation of LAST, which attains higher EER than its diffusion-based counterpart for every encoder in Table~\ref{tab:generality}, with two content encoders that realize different operating points on the privacy--utility trade-off: HuBERT-Large retains more linguistic detail and favors intelligibility, whereas ContentVec~\cite{qian2022contentvec} explicitly suppresses speaker information in its features and favors privacy. With ContentVec, LAST surpasses both baselines in both EER and WER, bringing EER within 2.5 points of the 50\% chance level on both partitions; with HuBERT-Large, it attains the lowest WER of all systems at an EER close to that of ECSA (39.05\% vs.\ 40.49\%, averaged over partitions). Crucially, this flexibility comes from the encoder choice alone under an identical training scheme, and Table~\ref{tab:generality} shows that LAST raises EER over the reconstruction baseline for every encoder, so the privacy gain does not stem from the encoder alone. Both baselines are purpose-built for anonymization alone, whereas each LAST variant is a general speaker-transformation model that performs conversion with the same weights; even so, the best EER and the best WER in Table~\ref{tab:vpc} are both achieved by LAST. The Appendix extends the ASV-based anonymization evaluation to unseen languages, confirming consistent privacy gains.

\begin{table}[t]
\centering
\small
\begin{tabular}{l cc cc}
\toprule
& \multicolumn{2}{c}{EER (\%)} & \multicolumn{2}{c}{WER (\%)$\downarrow$} \\
\cmidrule(lr){2-3} \cmidrule(lr){4-5}
System & dev & test & dev & test \\
\midrule
ECSA  & 41.28 & 39.69 & 2.40 & 2.52 \\
EASY & \underline{46.67} & \underline{45.10} & 2.71 & 2.69 \\
\midrule
LAST-GAN (HuBERT-Large) & 41.76 & 36.34 & \textbf{1.98} & \textbf{1.99} \\
LAST-GAN (ContentVec)   & \textbf{47.80} & \textbf{47.69} & \underline{2.09} & \underline{2.11} \\
\bottomrule
\end{tabular}
\caption{Anonymization results under VPC 2024 with the semi-informed attacker. Both LAST variants use the GAN instantiation. EER closer to 50\% indicates stronger privacy. Bold marks the best result and underline the second best.}
\label{tab:vpc}
\end{table}

\begin{table*}[t]
\centering
\small
\setlength{\tabcolsep}{4.5pt}
\begin{tabular}{lll ccc ccc cc}
\toprule
& & & \multicolumn{3}{c}{en} & \multicolumn{3}{c}{zh} & \multicolumn{2}{c}{VPC 2024} \\
\cmidrule(lr){4-6} \cmidrule(lr){7-9} \cmidrule(lr){10-11}
Paradigm & Encoder & Method & WER (\%)$\downarrow$ & SS-S$\downarrow$ & SS-R$\uparrow$ & WER (\%)$\downarrow$ & SS-S$\downarrow$ & SS-R$\uparrow$ & EER (\%) & WER (\%)$\downarrow$ \\
\midrule
\multirow{9}{*}{GAN}       & \multirow{3}{*}{HuBERT-Large} & Zero-VC  & 3.11 & \textbf{0.163} & 0.445 & 23.24 & \textbf{0.234} & 0.364 & --    & --   \\
                           &                               & w/o LAST & \textbf{2.40} & 0.397 & 0.371 & \textbf{3.06}  & 0.431 & 0.424 & 23.86 & \textbf{1.98} \\
                           &                               & w/ LAST  & 2.74 & 0.269 & \textbf{0.519} & 3.84  & 0.346 & \textbf{0.516} & \textbf{39.05} & \textbf{1.98} \\
\cmidrule(lr){2-11}
                           & \multirow{3}{*}{ContentVec}   & Zero-VC  & 3.99 & \textbf{0.157} & 0.474 & 51.42 & \textbf{0.220} & 0.388 & --    & --   \\
                           &                               & w/o LAST & \textbf{3.24} & 0.244 & 0.484 & \textbf{4.25}  & 0.310 & 0.492 & 44.12 & 2.11 \\
                           &                               & w/ LAST  & 3.42 & 0.199 & \textbf{0.543} & 5.66  & 0.291 & \textbf{0.515} & \textbf{47.75} & \textbf{2.10} \\
\cmidrule(lr){2-11}
                           & \multirow{3}{*}{WavLM-Large}  & Zero-VC  & 2.91 & \textbf{0.161} & 0.423 & 16.71 & \textbf{0.249} & 0.368 & --    & --   \\
                           &                               & w/o LAST & \textbf{2.43} & 0.457 & 0.325 & \textbf{2.65}  & 0.478 & 0.410 & 22.27 & 2.06 \\
                           &                               & w/ LAST  & 2.48 & 0.294 & \textbf{0.505} & 3.21  & 0.378 & \textbf{0.512} & \textbf{35.69} & \textbf{1.98} \\
\midrule
\multirow{9}{*}{Diffusion} & \multirow{3}{*}{HuBERT-Large} & Zero-VC  & 5.58 & \textbf{0.165} & 0.415 & 52.74 & \textbf{0.265} & 0.436 & --    & --   \\
                           &                               & w/o LAST & \textbf{2.67} & 0.396 & 0.344 & \textbf{2.64}  & 0.454 & 0.501 & 13.85 & 2.05 \\
                           &                               & w/ LAST  & 2.89 & 0.264 & \textbf{0.463} & 5.21  & 0.363 & \textbf{0.569} & \textbf{31.40} & \textbf{1.99} \\
\cmidrule(lr){2-11}
                           & \multirow{3}{*}{ContentVec}   & Zero-VC  & 6.78 & \textbf{0.143} & 0.525 & 132.49 & \textbf{0.257} & 0.556 & --    & --   \\
                           &                               & w/o LAST & \textbf{3.24} & 0.245 & 0.496 & \textbf{4.01}   & 0.344 & 0.586 & 41.75 & \textbf{2.06} \\
                           &                               & w/ LAST  & 4.33 & 0.184 & \textbf{0.540} & 5.85  & 0.301 & \textbf{0.594} & \textbf{47.59} & 2.17 \\
\cmidrule(lr){2-11}
                           & \multirow{3}{*}{WavLM-Large}  & Zero-VC  & 4.98 & \textbf{0.165} & 0.447 & 50.43 & \textbf{0.279} & 0.479 & --    & --   \\
                           &                               & w/o LAST & \textbf{2.62} & 0.444 & 0.315 & \textbf{2.13}  & 0.492 & 0.484 & 13.28 & 2.02 \\
                           &                               & w/ LAST  & 2.72 & 0.289 & \textbf{0.464} & 4.14  & 0.375 & \textbf{0.568} & \textbf{29.13} & \textbf{1.96} \\
\bottomrule
\end{tabular}
\caption{Effect of LAST across generative paradigms and content encoders. Zero-VC constructs paired supervision with an off-the-shelf anonymization model and is evaluated only for conversion. All models are trained only on English, so Chinese constitutes an unseen language. Diffusion models use a shorter training schedule here than in Tables~\ref{tab:sota_vc}--\ref{tab:multilingual}. EER and WER under VPC 2024 are averaged over the dev and test partitions. Bold marks the best result within each configuration.}
\label{tab:generality}
\end{table*}

\subsection{Effectiveness Across Paradigms and Representations}

We next verify that the benefit of LAST is neither tied to a particular generative paradigm nor to a particular speech representation. For each combination of paradigm and content encoder, Table~\ref{tab:generality} compares three methods: Zero-VC~\cite{li2026zero}, which anonymizes the training speech with an off-the-shelf SA model to construct paired data and trains the model to recover the original speech from it; w/o LAST, which trains with the plain reconstruction of Eq.~(\ref{eq:stage1}); and w/ LAST. The Zero-VC rows are evaluated only for conversion, since their role is to isolate the effect of paired supervision on generalization to unseen languages; the VPC 2024 columns contrast w/ and w/o LAST to quantify the gain in anonymization. Table~\ref{tab:generality} presents three representative encoders: HuBERT-Large~\cite{hsu2021hubert}, ContentVec~\cite{qian2022contentvec}, and WavLM-Large~\cite{chen2022wavlm}. The Appendix extends this study to additional encoders.

Across all configurations, w/ LAST reduces SS-S, raises SS-R, and increases EER by 3.6 to 17.6 points toward chance level, while maintaining WER below 6\% on both languages. Zero-VC suppresses SS-S most aggressively, but its Chinese WER degrades severely in every configuration, reaching 132.49\% in the worst case, demonstrating that paired supervision binds the learned transformation to the training language. The w/o LAST baseline attains slightly lower WER but fails to suppress source-speaker leakage: SS-S remains as high as 0.492, EER falls to 13.28\%, and SS-R is consistently lower. In contrast, LAST suppresses leakage while preserving intelligibility on the unseen language. Moreover, these gains hold across generative paradigms and self-supervised representations, indicating that the benefit of LAST is independent of the underlying architecture.

\subsection{Ablation Studies}

Beyond the paradigm and encoder study above, we ablate the design choices of LAST on SEED-TTS-Eval; the complete tables and figures are provided in the Appendix, and we summarize the findings here. (i) \emph{Rotation angle}: SS-R exceeds the w/o LAST baseline at every training angle $\alpha$ and keeps growing as $\alpha$ approaches $\pi$, while WER stays close to the baseline throughout, supporting the choice of $\mathcal{T}_\pi$ in Eq.~(\ref{eq:simplified}). Consistent with this, since random speaker embeddings are nearly orthogonal to the source, using them in place of $\mathcal{T}_\pi$ (e.g., as in SelfVC) behaves like $\alpha = \pi/2$ and trails $\alpha = \pi$. (ii) \emph{Mixing plain reconstruction}: mixing leaves the GAN-based model essentially unaffected but reduces the Chinese WER of the diffusion-based model from 9.52\% to 4.55\%, indicating that artifacts accumulated in model-generated speech harm the unseen language most, and that GAN-based training is considerably more robust to the quality of its intermediate audio. (iii) \emph{Denoising steps in self-anonymization}: for the diffusion-based model, we vary the number of denoising steps used to synthesize the self-anonymized rendition. Relative to the full 25-step schedule, four steps already attain 98\% of its SS-R, and a single step attains 96\%, both far above the w/o LAST baseline, while WER stays only marginally above the baseline throughout. (iv) \emph{Timbre prompt}: the proposed WavLM prompt matches the conventional mel-spectrogram prompt in WER and prosody preservation while surpassing it in SS-R (0.405 to 0.471 on English, 0.502 to 0.572 on Chinese), confirming that the substitution required by self-anonymization training does not compromise in-context learning. (v) \emph{Training budget allocation}: when a fixed training budget is divided between the two stages, allocating a moderate share to the second stage already realizes the full benefit, and performance remains stable across the splits we tested. 

For a heuristic understanding, the Appendix further characterizes the intermediate self-anonymized audio across rotation angles and denoising step counts, and additionally provides a sweep over the mixing probability $r$.

\section{Conclusion and Future Work}
We presented LAST, which reformulates voice conversion and speaker anonymization as a self-supervised speaker-transformation problem. By recovering speech from source-dissimilar renditions produced with a distribution-preserving transformation, LAST suppresses source-speaker leakage without binding identity manipulation to training languages. Experiments across generative paradigms and speech representations show consistent gains in both conversion and anonymization, together with strong generalization to unseen languages, where a mild non-native accent remains the main audible trace of language shift. For future work, we plan to reduce this accent through post-training, and to extend the evaluation to the VPC 2026 protocol and to code-switching speech, where languages alternate within a single utterance and language-agnostic behavior matters most.

\section*{Acknowledgments}
This work was supported by the National Natural Science Foundation of China (Grant No.~62376237) and the Program for Guangdong Introducing Innovative and Entrepreneurial Teams (Grant No.~2023ZT10X044).

\bibliography{aaai2027}

\clearpage
\appendix

\section{A. Implementation Details}

LAST instantiates the synthesis model $M_\theta$ under two generative
paradigms: a GAN-based instantiation that extends
HiFi-GAN~\cite{kong2020hifi}, and a diffusion-based instantiation that
follows the diffusion transformer of Seed-VC~\cite{liu2024zero}. 
For all content encoders studied in this paper, we use the
output of the last layer as the content features $c$. We
describe each architecture and its training objective below.

\subsection{A.1 GAN-Based Instantiation}

The generator keeps the architecture of the HiFi-GAN generator but
takes the frame-level content features $c$ rather than a
mel-spectrogram as input, and conditions its residual blocks on the
speaker embedding $e$, a conditioning scheme similar to that of
HiFi-VC~\cite{kashkin2022hifi}. 
Concretely, the hidden feature
map $h_b$ of the $b$-th residual block is modulated as
\begin{equation}
h_b \leftarrow h_b + W_b\,e,
\end{equation}
where the block-specific projection $W_b$ is implemented as
a stack of three weight-normalized $1 \times 1$ convolutional layers
without nonlinearity, and the projected embedding 
is broadcast along the time axis. 
Since the generator maps
content features directly to the waveform, it serves jointly as
decoder and vocoder, with no intermediate mel-spectrogram prediction.
The content encoders studied in this paper all produce features at a
frame rate of 50\,Hz, and audio is sampled at 16\,kHz; the generator
therefore upsamples by factors of $[8, 5, 4, 2]$, a total factor of
320.

Training follows the HiFi-GAN objective with its multi-period and
multi-scale discriminators. Let $\phi(\cdot)$ denote the
mel-spectrogram transform with an FFT size of 1024, a Hann window of
1024 samples, a hop size of 320 samples (matching the 50\,Hz frame rate
at 16\,kHz), 80 mel filterbank channels, and a frequency range of
0--8000\,Hz; the diffusion-based instantiation uses the same transform.
Let $\|\cdot\|_1$ denote the mean absolute error over all elements.
The mel-spectrogram reconstruction loss is
\begin{equation}
\mathcal{L}_\mathrm{mel}
= \mathbb{E}\big[\, \| \phi(s) - \phi(\hat{s}) \|_1 \,\big].
\end{equation}

\begin{table}[t!]
\centering
\small
\begin{tabular}{l cc}
\toprule
Hyperparameter & GAN & Diffusion \\
\midrule
Layers / blocks               & 4 & 13 \\
Hidden dimension              & 512 & 512 \\
Attention heads               & -- & 8 \\
Optimizer                     & \multicolumn{2}{c}{AdamW} \\
$(\beta_1, \beta_2)$          & (0.8, 0.99) & (0.9, 0.99) \\
Peak / min learning rate      & $6{\times}10^{-4}$ / $10^{-6}$ & $10^{-4}$ / $10^{-6}$ \\
Learning rate schedule                  & \multicolumn{2}{c}{cosine} \\
Weight decay                  & \multicolumn{2}{c}{0.01} \\
Batch size                    & 8 (static) & dynamic \\
Stage-1 steps (comparison)    & 30,000 & 1,000,000 \\
Stage-2 steps (comparison)    & 20,000 & 1,000,000 \\
Stage-1 steps (ablation)      & 30,000 & 30,000 \\
Stage-2 steps (ablation)      & 20,000 & 20,000 \\
Mixing probability $r$        & \multicolumn{2}{c}{0.0035} \\
Self-anon.\ denoising steps   & -- & 4 \\
Self-anon.\ CFG              & -- & 0.7 \\
Inference denoising steps     & -- & 25 \\
Inference CFG                 & -- & 2.0 \\
\bottomrule
\end{tabular}
\caption{Training hyperparameters of the two instantiations of LAST.
Comparison denotes the schedule used for the comparison with
state-of-the-art systems, and ablation the shorter schedule used in
Table~\ref{tab:generality} and the ablation studies. Both paradigms share the same learning rate schedule, weight decay, mixing
probability, and hardware; additional details are given in the text.}
\label{tab:supp_hyper}
\end{table}

The generator adversarial loss uses the least-squares formulation and
sums over the $K$ sub-discriminators:
\begin{equation}
\mathcal{L}_\mathrm{adv}
= \mathbb{E}\Big[ \sum_{k=1}^{K} \big(D_k(\hat{s}) - 1\big)^2 \Big].
\end{equation}
The discriminator is trained with the corresponding least-squares
objective:
\begin{equation}
\mathcal{L}_D
= \mathbb{E}\Big[ \sum_{k=1}^{K}
  \big(D_k(s) - 1\big)^2 + D_k(\hat{s})^2 \Big].
\end{equation}
Training is further stabilized by the feature matching loss
\begin{equation}
\mathcal{L}_\mathrm{fm}
= \mathbb{E}\Big[ \sum_{k=1}^{K} \frac{1}{T_k} \sum_{i=1}^{T_k}
\big\| D_k^i(s) - D_k^i(\hat{s}) \big\|_1 \Big],
\end{equation}
where $D_k$ denotes the $k$-th sub-discriminator, $T_k$ the number of
its layers, and $D_k^i(\cdot)$ the feature map of its $i$-th layer.
The generator objective,
instantiating $\mathcal{L}(\hat{s}, s)$ for this paradigm, is the
weighted sum
\begin{equation}
\mathcal{L}_\mathrm{GAN}
= \lambda_\mathrm{mel}\,\mathcal{L}_\mathrm{mel}
+ \lambda_\mathrm{adv}\,\mathcal{L}_\mathrm{adv}
+ \lambda_\mathrm{fm}\,\mathcal{L}_\mathrm{fm},
\end{equation}
with $\lambda_\mathrm{mel} = 51$, $\lambda_\mathrm{adv} = 1$, and
$\lambda_\mathrm{fm} = 3$.

\subsection{A.2 Diffusion-Based Instantiation}

The diffusion-based model is a diffusion transformer
(DiT)~\cite{peebles2023scalable} that predicts mel-spectrograms and is
trained with flow matching~\cite{lipman2022flow}, following Seed-VC. The transformer adopts
U-ViT-style skip connections~\cite{bao2023all}, which keep the sequence length constant
across layers without downsampling, and uses rotary positional
embeddings~\cite{su2024roformer}; the diffusion time step is injected through adaptive layer
normalization. The input content features and the output
mel-spectrograms share the same 50\,Hz frame rate and are aligned
frame by frame, so we do not use the length regulator of Seed-VC. 
The speaker embedding is repeated
along the time axis and concatenated with the input sequence along the
feature dimension.

In-context learning follows the prompting scheme of Seed-VC: during
training, a random segment of the target utterance is kept clean and
serves as the acoustic prompt, while the remaining frames are noised
and constitute the denoising target; the loss is computed only on the
noised portion. Whereas Seed-VC fills the prompt segment with
ground-truth mel-spectrogram frames, our prompt branch carries the
corresponding frames of $p = E_p(s)$, the sixth-layer features of
WavLM-Large~\cite{chen2022wavlm}. At inference, the features of the entire reference
utterance serve as the prompt.

Training uses the conditional flow matching objective. With
$x_1 = \phi(s)$ the target mel-spectrogram, $x_0 \sim \mathcal{N}(0, I)$,
and the linear interpolation path $x_t = (1 - t)\,x_0 + t\,x_1$, the
model estimates the velocity field
\begin{equation}
\mathcal{L}_\mathrm{Diff}
= \mathbb{E}_{t,\, x_0,\, x_1}
\big\| v_\theta(x_t, t, c, e, p) - (x_1 - x_0) \big\|_1 .
\end{equation}
At inference, the ODE is solved with 25 Euler steps unless otherwise
specified, and a pretrained HiFi-GAN vocoder operating at 16\,kHz with
upsampling factors $[8, 5, 4, 2]$ converts the predicted
mel-spectrogram to a waveform.

\subsection{A.3 Training Configuration}

Unless otherwise specified, models are trained on the English subset
of Emilia~\cite{he2024emilia}; the study on training-language coverage
additionally uses the full corpus.
Table~\ref{tab:supp_hyper} lists the hyperparameters of both instantiations.

Both instantiations train on utterances filtered to have a DNSMOS
score above 3.4. The speaker encoder $E_s$ receives a fixed 6\,s
segment of the utterance. For the GAN, each batch contains 8 utterances
of 4--6\,s (static batching). For the diffusion model, dynamic
batching packs utterances of 4--30\,s into each GPU with a maximum
total duration of 240\,s; the diffusion time step $t$ is sampled with
a cosine schedule, and gradients are clipped to a maximum norm of 1.0.
All models are implemented in PyTorch 2.8.0~\cite{paszke2019pytorch} and trained on $8 \times$
RTX 5090 GPUs (32\,GB) with bf16 mixed precision, under Linux (Ubuntu
22.04) with CUDA 12.9; owing to the computational cost, every
result reported in this paper is obtained from a single training and
evaluation run. 
The comparison schedule of the diffusion model uses 50,000
warmup steps for both stages; the ablation schedule uses 2,000 warmup
steps for stage 1 and 1,000 for stage 2 in both paradigms.

Both instantiations of LAST use the same WavLM-based speaker
verification model~\cite{chen2022large} as the speaker encoder $E_s$
and as the evaluation model for computing SS-R and SS-S on
SEED-TTS-Eval~\cite{anastassiou2024seed}, following its official evaluation protocol. 
We deliberately retain the official
metric so that our results remain directly comparable with published
numbers on this benchmark, and we address the natural question of
whether sharing the encoder inflates the similarity reported for
LAST. First, $E_s$ is frozen and receives no gradients, and both
training stages minimize reconstruction losses against real speech;
no similarity score is optimized at any point, so the coupling
between the model and the metric is limited to conditioning on
speaker embeddings, a design shared by modern VC systems in general.
Second, all LAST variants and their w/o LAST counterparts use the
same $E_s$, so every within-paper comparison and ablation is
unaffected by the choice of metric model. Third, for the
cross-system comparison, two measurements independent of this model
corroborate the SS-R results: the subjective SMOS in
Table~\ref{tab:sota_vc}, which involves no verification model, ranks
LAST highest on English and places its Chinese score within the 95\%
confidence interval of the best baseline; and the
ERes2Net~\cite{chen2023enhanced} similarity SS-R$^\dagger$ on the
multilingual test set, computed with a verification model unrelated
to WavLM, still ranks LAST highest on every language.

\begin{table}[t]
\centering
\small
\begin{tabular}{l ccccc}
\toprule
Language & \#Utt. & WER (\%) & SIG & BAK & OVRL \\
\midrule
en & 1,086 & 2.15 & 3.45 & 3.84 & 3.07 \\
zh & 2,018 & 1.25 & 3.60 & 3.90 & 3.21 \\
\midrule
de & 240 & 1.42 & 3.40 & 3.88 & 3.05 \\
es & 236 & 1.51 & 3.36 & 3.76 & 2.96 \\
fr & 181 & 2.34 & 3.41 & 3.91 & 3.07 \\
it & 230 & 1.54 & 3.40 & 3.81 & 3.01 \\
ja & 175 & 4.20 & 3.46 & 3.92 & 3.12 \\
ko & 252 & 2.92 & 3.46 & 3.94 & 3.12 \\
ru & 269 & 1.62 & 3.43 & 3.89 & 3.08 \\
\bottomrule
\end{tabular}
\caption{Composition of the test sets, together with the ground-truth
WER (computed with Paraformer for Chinese and Whisper-large-v3 for the
other languages) and DNSMOS scores. English and
Chinese are the official SEED-TTS-Eval test sets; the remaining
languages constitute our multilingual test set.}
\label{tab:supp_testset}
\end{table}

\begin{table*}[t]
\centering
\small
\begin{tabular}{ll cccccccc}
\toprule
System & Metric & de & es & fr & it & ja & ko & ru & Avg \\
\midrule
\multirow{3}{*}{Vevo2-FM}    & WER (\%)$\downarrow$          & 43.67 & 82.03 & 59.46 & 82.89 & 44.68 & 59.71 & 109.49 & 68.85 \\
                             & SS-R$\uparrow$           & 0.576 & 0.506 & 0.573 & 0.538 & 0.580 & 0.675 & 0.534  & 0.569 \\
                             & SS-R$^\dagger$$\uparrow$ & 0.637 & 0.604 & 0.623 & 0.634 & 0.609 & 0.709 & 0.617  & 0.633 \\
\midrule
\multirow{3}{*}{Vevo2}       & WER (\%)$\downarrow$          & 31.63 & 88.64 & 49.97 & 77.53 & 45.40 & 55.15 & 109.76 & 65.44 \\
                             & SS-R$\uparrow$           & \underline{0.636} & 0.536 & 0.610 & 0.559 & 0.629 & 0.707 & 0.555 & 0.605 \\
                             & SS-R$^\dagger$$\uparrow$ & 0.696 & 0.639 & 0.657 & 0.662 & 0.653 & 0.739 & 0.648 & 0.671 \\
\midrule
\multirow{3}{*}{Seed-VC}     & WER (\%)$\downarrow$          & 6.12 & 6.40 & 11.08 & 8.34 & \underline{7.71} & 7.78 & 6.70 & 7.73 \\
                             & SS-R$\uparrow$           & 0.624 & 0.610 & 0.600 & 0.614 & \underline{0.671} & \underline{0.713} & 0.670 & 0.643 \\
                             & SS-R$^\dagger$$\uparrow$ & \underline{0.718} & 0.694 & 0.676 & 0.699 & \underline{0.718} & \underline{0.758} & 0.725 & 0.713 \\
\midrule
\multirow{3}{*}{CosyVoice 3} & WER (\%)$\downarrow$          & \underline{4.97} & \underline{4.88} & \textbf{5.51} & \underline{6.19} & 7.88 & \underline{6.19} & \underline{6.69} & \underline{6.04} \\
                             & SS-R$\uparrow$           & 0.627 & \underline{0.623} & \underline{0.620} & \underline{0.633} & 0.666 & 0.706 & \underline{0.689} & \underline{0.652} \\
                             & SS-R$^\dagger$$\uparrow$ & 0.713 & \underline{0.704} & \underline{0.696} & \underline{0.715} & 0.711 & 0.751 & \underline{0.728} & \underline{0.717} \\
\midrule
\multirow{3}{*}{LAST (HuBERT-Large)} & WER (\%)$\downarrow$  & \textbf{4.53} & \textbf{3.30} & \underline{5.64} & \textbf{3.58} & \textbf{6.85} & \textbf{5.79} & \textbf{5.13} & \textbf{4.97} \\
                             & SS-R$\uparrow$           & \textbf{0.725} & \textbf{0.707} & \textbf{0.712} & \textbf{0.718} & \textbf{0.729} & \textbf{0.772} & \textbf{0.755} & \textbf{0.731} \\
                             & SS-R$^\dagger$$\uparrow$ & \textbf{0.760} & \textbf{0.738} & \textbf{0.733} & \textbf{0.755} & \textbf{0.739} & \textbf{0.776} & \textbf{0.765} & \textbf{0.752} \\
\bottomrule
\end{tabular}
\caption{Complete comparison with state-of-the-art VC systems on the multilingual test set, including Vevo2-FM and the complete Vevo2 pipeline. SS-R is computed with the WavLM-based verification model and SS-R$^\dagger$ with ERes2Net. All test languages are unseen for LAST; CosyVoice 3 covers all of them in training, while Seed-VC and Vevo2 cover de, fr, ja, and ko, and additionally inherit exposure to all seven languages through their Whisper-small and Whisper-medium content encoders~\cite{radford2023robust}, respectively. Bold marks the best result and underline the second best.}
\label{tab:supp_multilingual_full}
\end{table*}

\section{B. Evaluation Details}

\subsection{B.1 Test Set Composition}

The English test set of SEED-TTS-Eval~\cite{anastassiou2024seed} contains 1,086 utterances drawn
from Common Voice~\cite{ardila2020common}, and the Chinese test set contains 2,018 utterances
drawn from DiDiSpeech-2~\cite{guo2021didispeech}. The multilingual test set covers German,
Spanish, French, Italian, Japanese, Korean, and Russian, and is
likewise constructed from Common Voice~\cite{ardila2020common}. For each language, we collect
candidate utterance pairs and filter them to approximate the recording
quality of SEED-TTS-Eval, 
removing utterances that meet either of the following conditions: (i)~ground-truth WER
exceeds 12.5\%, the 95th percentile of the English test set of SEED-TTS-Eval,
indicating that the transcription or recording is unreliable;
(ii)~DNSMOS overall quality (OVRL) is below 2.5, well below the average of the
English and Chinese test sets of SEED-TTS-Eval.
Table~\ref{tab:supp_testset} summarizes the resulting composition,
together with the ground-truth WER (computed with
Paraformer~\cite{gao2023funasr} for Chinese and
Whisper-large-v3~\cite{radford2023robust} for the other languages) and
DNSMOS scores~\cite{reddy2022dnsmos}.

\subsection{B.2 Additional Objective Metrics}

\paragraph{F0 Pearson correlation (FPC).}
FPC measures prosody preservation as the Pearson correlation between
the F0 contours of the source and the converted utterance, computed
over voiced frames after temporal alignment; higher is better. FPC
is reported only where prosody transfer is directly at stake: in the
timbre-prompt ablation (Appendix~D.4), because the prompt type
controls how prosody information reaches the model, and in the
characterization of the intermediate audio (Appendix~D.6), where FPC
tracks how quickly the synthesized rendition converges with the
denoising step count. In all other experiments the prompt type is
fixed and FPC differences across methods are negligible, so we omit
the metric there for clarity.

\paragraph{DNSMOS.}
DNSMOS~\cite{reddy2022dnsmos} is a reference-free estimator of
perceptual quality that outputs signal quality (SIG), background
noise quality (BAK), and overall quality (OVRL) scores. We use it in
two places: to filter the training utterances (Appendix~A.3) and to
control the recording quality of the multilingual test set
(Appendix~B.1). We do not use DNSMOS to score system outputs, since
naturalness in the main comparisons is assessed by human listeners
through NMOS, which covers the same aspect with higher fidelity.

\subsection{B.3 Subjective Evaluation Protocol}

Listening tests are conducted on SEED-TTS-Eval for speaker similarity
(SMOS) and naturalness (NMOS). 
The test samples comprise 20 Chinese and English utterance pairs, each assessed by 10 listeners.
In each trial, raters hear a converted utterance together with the
reference utterance of the target speaker, and assign two scores to the
same audio on five-point scales: an SMOS score for whether the two
voices belong to the same speaker, and an NMOS score for the
naturalness of the converted utterance. Scores are reported with 95\%
confidence intervals.

\begin{table*}[t!]
\centering
\small
\begin{tabular}{lll ccc ccc}
\toprule
& & & \multicolumn{3}{c}{en} & \multicolumn{3}{c}{zh} \\
\cmidrule(lr){4-6} \cmidrule(lr){7-9}
Paradigm & Encoder & Method & WER (\%)$\downarrow$ & SS-S$\downarrow$ & SS-R$\uparrow$ & WER (\%)$\downarrow$ & SS-S$\downarrow$ & SS-R$\uparrow$ \\
\midrule
\multirow{18}{*}{GAN}       & \multirow{3}{*}{HuBERT-Base}   & Zero-VC  & 3.82 & \textbf{0.177} & 0.430 & 20.27 & \textbf{0.258} & 0.395 \\
                            &                                & w/o LAST & \textbf{2.53} & 0.454 & 0.314 & \textbf{2.94}  & 0.499 & 0.417 \\
                            &                                & w/ LAST  & 2.83 & 0.302 & \textbf{0.503} & 3.67  & 0.391 & \textbf{0.516} \\
\cmidrule(lr){2-9}
                            & \multirow{3}{*}{HuBERT-Large}  & Zero-VC  & 3.11 & \textbf{0.163} & 0.445 & 23.24 & \textbf{0.234} & 0.364 \\
                            &                                & w/o LAST & \textbf{2.40} & 0.397 & 0.371 & \textbf{3.06}  & 0.431 & 0.424 \\
                            &                                & w/ LAST  & 2.74 & 0.269 & \textbf{0.519} & 3.84  & 0.346 & \textbf{0.516} \\
\cmidrule(lr){2-9}
                            & \multirow{3}{*}{ContentVec}    & Zero-VC  & 3.99 & \textbf{0.157} & 0.474 & 51.42 & \textbf{0.220} & 0.388 \\
                            &                                & w/o LAST & \textbf{3.24} & 0.244 & 0.484 & \textbf{4.25}  & 0.310 & 0.492 \\
                            &                                & w/ LAST  & 3.42 & 0.199 & \textbf{0.543} & 5.66  & 0.291 & \textbf{0.515} \\
\cmidrule(lr){2-9}
                            & \multirow{3}{*}{WavLM-Base}    & Zero-VC  & 3.90 & \textbf{0.167} & 0.446 & 24.62 & \textbf{0.244} & 0.400 \\
                            &                                & w/o LAST & 2.95 & 0.326 & 0.424 & \textbf{3.26}  & 0.370 & 0.461 \\
                            &                                & w/ LAST  & \textbf{2.86} & 0.241 & \textbf{0.526} & 4.53  & 0.333 & \textbf{0.518} \\
\cmidrule(lr){2-9}
                            & \multirow{3}{*}{WavLM-Base+}   & Zero-VC  & 3.31 & \textbf{0.167} & 0.419 & 19.09 & \textbf{0.254} & 0.375 \\
                            &                                & w/o LAST & \textbf{2.66} & 0.328 & 0.424 & \textbf{3.09}  & 0.368 & 0.473 \\
                            &                                & w/ LAST  & 2.90 & 0.247 & \textbf{0.515} & 4.34  & 0.333 & \textbf{0.514} \\
\cmidrule(lr){2-9}
                            & \multirow{3}{*}{WavLM-Large}   & Zero-VC  & 2.91 & \textbf{0.161} & 0.423 & 16.71 & \textbf{0.249} & 0.368 \\
                            &                                & w/o LAST & \textbf{2.43} & 0.457 & 0.325 & \textbf{2.65}  & 0.478 & 0.410 \\
                            &                                & w/ LAST  & 2.48 & 0.294 & \textbf{0.505} & 3.21  & 0.378 & \textbf{0.512} \\
\midrule
\multirow{18}{*}{Diffusion} & \multirow{3}{*}{HuBERT-Base}   & Zero-VC  & 7.44 & \textbf{0.161} & \textbf{0.525} & 83.74 & \textbf{0.274} & 0.578 \\
                            &                                & w/o LAST & \textbf{2.87} & 0.441 & 0.360 & \textbf{2.58}  & 0.494 & 0.511 \\
                            &                                & w/ LAST  & 3.46 & 0.260 & 0.508 & 6.02  & 0.363 & \textbf{0.604} \\
\cmidrule(lr){2-9}
                            & \multirow{3}{*}{HuBERT-Large}  & Zero-VC  & 5.58 & \textbf{0.165} & 0.415 & 52.74 & \textbf{0.265} & 0.436 \\
                            &                                & w/o LAST & \textbf{2.67} & 0.396 & 0.344 & \textbf{2.64}  & 0.454 & 0.501 \\
                            &                                & w/ LAST  & 2.89 & 0.264 & \textbf{0.463} & 5.21  & 0.363 & \textbf{0.569} \\
\cmidrule(lr){2-9}
                            & \multirow{3}{*}{ContentVec}    & Zero-VC  & 6.78 & \textbf{0.143} & 0.525 & 132.49 & \textbf{0.257} & 0.556 \\
                            &                                & w/o LAST & \textbf{3.24} & 0.245 & 0.496 & \textbf{4.01}   & 0.344 & 0.586 \\
                            &                                & w/ LAST  & 4.33 & 0.184 & \textbf{0.540} & 5.85   & 0.301 & \textbf{0.594} \\
\cmidrule(lr){2-9}
                            & \multirow{3}{*}{WavLM-Base}    & Zero-VC  & 6.92 & \textbf{0.148} & 0.529 & 101.57 & \textbf{0.275} & 0.574 \\
                            &                                & w/o LAST & \textbf{2.79} & 0.322 & 0.448 & \textbf{3.04}   & 0.389 & 0.559 \\
                            &                                & w/ LAST  & 3.64 & 0.215 & \textbf{0.531} & 7.84   & 0.329 & \textbf{0.599} \\
\cmidrule(lr){2-9}
                            & \multirow{3}{*}{WavLM-Base+}   & Zero-VC  & 6.08 & \textbf{0.152} & 0.516 & 89.15 & \textbf{0.274} & 0.564 \\
                            &                                & w/o LAST & \textbf{2.70} & 0.335 & 0.446 & \textbf{3.17}  & 0.404 & 0.569 \\
                            &                                & w/ LAST  & 3.72 & 0.224 & \textbf{0.531} & 8.08  & 0.333 & \textbf{0.601} \\
\cmidrule(lr){2-9}
                            & \multirow{3}{*}{WavLM-Large}   & Zero-VC  & 4.98 & \textbf{0.165} & 0.447 & 50.43 & \textbf{0.279} & 0.479 \\
                            &                                & w/o LAST & \textbf{2.62} & 0.444 & 0.315 & \textbf{2.13}  & 0.492 & 0.484 \\
                            &                                & w/ LAST  & 2.72 & 0.289 & \textbf{0.464} & 4.14  & 0.375 & \textbf{0.568} \\
\bottomrule
\end{tabular}
\caption{Effect of LAST across generative paradigms and content encoders, evaluated on SEED-TTS-Eval. Zero-VC is evaluated only for conversion. All models are trained only on English, so Chinese constitutes an unseen language. Bold marks the best result within each configuration.}
\label{tab:supp_encoders}
\end{table*}

\subsection{B.4 VPC 2024 Setting}

We follow the VPC 2024 protocol~\cite{tomashenko2024voiceprivacy}. The evaluation data are derived from
LibriSpeech~\cite{panayotov2015librispeech}: the dev and test partitions each consist of an enrollment
set and a trial set, with gender-separated trial lists. For LAST,
anonymization is performed at the utterance level and is parameterized
by a random seed that determines the orthogonal rotation matrix
$W_{\pi/2}$ used in $\mathcal{T}_{\pi/2}$.

Privacy is evaluated against the \emph{semi-informed} attacker, the
strongest attack model defined in the protocol. The attacker has full
access to the anonymization system---its architecture, weights, and
inference code---and can run it on arbitrary data; crucially, however,
the attacker does not know the random seed used to generate the
rotation matrix on the user side. The attacker therefore samples its
own seed, obtaining a different rotation matrix drawn from the same
distribution, and uses it to anonymize LibriSpeech train-clean-360, on
which an ECAPA-TDNN ASV model is retrained so that it adapts to the
characteristics of anonymized speech; the enrollment utterances are
anonymized in the same way with the attacker's rotation matrix to
reduce the mismatch between the enrollment and trial sides. EER is
then computed from the scores of this retrained ASV model, separately
for the female and male trial lists of each partition; an EER of 50\%
corresponds to chance level, i.e., the strongest possible privacy.

Utility is measured with the fixed evaluation models provided by the
protocol, both trained on original (unanonymized) data.
Intelligibility is assessed by the WER of the anonymized trial
utterances under the official ASR evaluation model, a
wav2vec2-large-960h-lv60-self model finetuned on LibriSpeech
train-960 with the SpeechBrain recipe~\cite{ravanelli2021speechbrain}. Emotion preservation is
assessed on IEMOCAP~\cite{busso2008iemocap}: anonymized utterances are scored by the official
SER evaluation model, a wav2vec2-based classifier trained separately
on the original training subset of each cross-validation fold, and
performance is reported as the unweighted average recall (UAR) over
emotion classes on the development and evaluation sets, averaged
across folds.

\subsection{B.5 Multilingual Anonymization Setting}

To verify that the anonymization gains of LAST extend beyond English, we pair the multilingual evaluation data of VPC 2026 Track~2~\cite{miao2026voiceprivacy} with the semi-informed attacker of VPC 2024, as the official VPC 2026 evaluation suite was still being updated at the time of writing. Specifically, we cover all four languages ranked in VPC 2026 Track~2---English (en), German (de), French (fr), and Spanish (es)---whose training, development, and test partitions for privacy and intelligibility evaluation are all derived from Multilingual LibriSpeech (MLS)~\cite{pratap2020mls}.

We evaluate the GAN-based LAST models with HuBERT-Large and ContentVec (as in Table~\ref{tab:vpc}) together with their w/o LAST counterparts; all models are trained only on English, so German, French, and Spanish constitute unseen languages. Each model is evaluated independently on each language. Privacy is assessed by training an ECAPA-TDNN ASV attacker from scratch on anonymized training speech of that language, with enrollment utterances anonymized on the attacker side and trial utterances on the user side. Intelligibility is measured by the WER of anonymized speech under Whisper-large-v3~\cite{radford2023robust}, as the official VPC 2024 ASR model is English-only. Both EER and WER are reported as averages over the dev and test partitions.

\begin{table*}[t]
\centering
\small
\begin{tabular}{lll cccc cc cc}
\toprule
& & & \multicolumn{4}{c}{EER (\%)} & \multicolumn{2}{c}{WER (\%)$\downarrow$} & \multicolumn{2}{c}{UAR (\%)$\uparrow$} \\
\cmidrule(lr){4-7} \cmidrule(lr){8-9} \cmidrule(lr){10-11}
& & & \multicolumn{2}{c}{dev} & \multicolumn{2}{c}{test} & \multirow{2}{*}{dev} & \multirow{2}{*}{test} & \multirow{2}{*}{dev} & \multirow{2}{*}{test} \\
\cmidrule(lr){4-5} \cmidrule(lr){6-7}
Paradigm & Encoder & Method & female & male & female & male & & & & \\
\midrule
\multirow{12}{*}{GAN}       & \multirow{2}{*}{HuBERT-Base}   & w/o LAST & 29.52 & 13.51 & 23.54 & 14.74 & \textbf{2.01} & \textbf{2.05} & \textbf{50.57} & \textbf{51.76} \\
                            &                                & w/ LAST  & \textbf{40.37} & \textbf{35.73} & \textbf{31.93} & \textbf{42.28} & 2.05 & \textbf{2.05} & 44.37 & 44.14 \\
\cmidrule(lr){2-11}
                            & \multirow{2}{*}{HuBERT-Large}  & w/o LAST & 29.12 & 17.20 & 25.55 & 23.57 & \textbf{1.97} & 2.00 & \textbf{49.34} & \textbf{52.76} \\
                            &                                & w/ LAST  & \textbf{47.19} & \textbf{36.33} & \textbf{33.96} & \textbf{38.72} & 1.98 & \textbf{1.99} & 46.58 & 49.05 \\
\cmidrule(lr){2-11}
                            & \multirow{2}{*}{ContentVec}    & w/o LAST & 47.73 & 43.48 & 46.53 & 38.73 & 2.12 & \textbf{2.09} & \textbf{43.58} & \textbf{43.20} \\
                            &                                & w/ LAST  & \textbf{50.14} & \textbf{45.46} & \textbf{49.45} & \textbf{45.93} & \textbf{2.09} & 2.11 & 41.07 & 42.70 \\
\cmidrule(lr){2-11}
                            & \multirow{2}{*}{WavLM-Base}    & w/o LAST & 37.79 & 25.93 & 31.75 & 29.62 & \textbf{2.01} & 2.03 & \textbf{48.43} & \textbf{51.15} \\
                            &                                & w/ LAST  & \textbf{42.33} & \textbf{38.51} & \textbf{36.87} & \textbf{43.42} & 2.04 & \textbf{2.00} & 45.07 & 45.34 \\
\cmidrule(lr){2-11}
                            & \multirow{2}{*}{WavLM-Base+}   & w/o LAST & 40.34 & 30.90 & 26.10 & 35.83 & 2.02 & 2.02 & \textbf{48.41} & \textbf{49.04} \\
                            &                                & w/ LAST  & \textbf{49.57} & \textbf{42.86} & \textbf{42.38} & \textbf{44.78} & \textbf{2.01} & \textbf{2.01} & 43.16 & 42.95 \\
\cmidrule(lr){2-11}
                            & \multirow{2}{*}{WavLM-Large}   & w/o LAST & 33.50 & 17.07 & 24.23 & 14.30 & 2.05 & 2.06 & \textbf{51.03} & \textbf{52.29} \\
                            &                                & w/ LAST  & \textbf{40.48} & \textbf{35.53} & \textbf{31.39} & \textbf{35.36} & \textbf{1.95} & \textbf{2.02} & 47.76 & 48.99 \\
\midrule
\multirow{12}{*}{Diffusion} & \multirow{2}{*}{HuBERT-Base}   & w/o LAST & 17.45 & 11.56 & 10.48 & 8.84  & \textbf{2.09} & \textbf{1.93} & \textbf{50.45} & \textbf{52.05} \\
                            &                                & w/ LAST  & \textbf{38.27} & \textbf{36.58} & \textbf{35.73} & \textbf{34.85} & 2.16 & 2.01 & 44.37 & 45.85 \\
\cmidrule(lr){2-11}
                            & \multirow{2}{*}{HuBERT-Large}  & w/o LAST & 22.74 & 13.59 & 10.48 & 8.59  & 2.16 & 1.93 & \textbf{49.42} & \textbf{51.07} \\
                            &                                & w/ LAST  & \textbf{34.63} & \textbf{32.03} & \textbf{28.87} & \textbf{30.05} & \textbf{2.07} & \textbf{1.90} & 41.92 & 44.25 \\
\cmidrule(lr){2-11}
                            & \multirow{2}{*}{ContentVec}    & w/o LAST & 45.96 & 42.25 & 32.83 & 45.96 & \textbf{2.11} & \textbf{2.01} & \textbf{43.21} & \textbf{45.24} \\
                            &                                & w/ LAST  & \textbf{48.73} & \textbf{47.82} & \textbf{42.26} & \textbf{51.57} & 2.23 & 2.11 & 43.08 & 44.72 \\
\cmidrule(lr){2-11}
                            & \multirow{2}{*}{WavLM-Base}    & w/o LAST & 33.08 & 21.95 & 29.75 & 20.66 & \textbf{2.01} & \textbf{2.00} & \textbf{47.06} & \textbf{50.09} \\
                            &                                & w/ LAST  & \textbf{43.39} & \textbf{44.90} & \textbf{42.86} & \textbf{42.14} & 2.22 & 2.29 & 43.24 & 46.00 \\
\cmidrule(lr){2-11}
                            & \multirow{2}{*}{WavLM-Base+}   & w/o LAST & 30.87 & 20.15 & 20.33 & 18.98 & \textbf{2.00} & \textbf{2.06} & \textbf{45.99} & \textbf{49.04} \\
                            &                                & w/ LAST  & \textbf{41.54} & \textbf{39.44} & \textbf{43.19} & \textbf{40.18} & 2.19 & 2.16 & 44.63 & 45.25 \\
\cmidrule(lr){2-11}
                            & \multirow{2}{*}{WavLM-Large}   & w/o LAST & 21.87 & 11.41 & 13.03 & 6.82  & 2.08 & 1.96 & \textbf{49.78} & \textbf{52.20} \\
                            &                                & w/ LAST  & \textbf{30.87} & \textbf{30.28} & \textbf{27.47} & \textbf{27.90} & \textbf{1.98} & \textbf{1.95} & 42.77 & 45.19 \\
\bottomrule
\end{tabular}
\caption{Complete anonymization results under the VPC 2024 protocol: EER against the semi-informed attacker on the female and male trials of the dev and test partitions, WER of anonymized speech, and speech emotion recognition performance in UAR. Bold marks the better result within each configuration.}
\label{tab:supp_vpc_full}
\end{table*}

\section{C. Additional Results}

\subsection{C.1 Complete Comparison on the Multilingual Test Set}

Table~\ref{tab:supp_multilingual_full} completes the multilingual
comparison of the main text with Vevo2-FM and the complete Vevo2
pipeline, which prepends the autoregressive stage to Vevo2-FM.
Vevo2-FM largely fails on this test set, with an average WER of
68.85\%, and the complete pipeline improves over it only marginally
(65.44\%): for both variants, WER on the four languages covered by
their training data (de, fr, ja, and ko) stays between 31.63\% and
59.71\%, and exceeds 109\% on Russian, which their training data does
not cover. The failure is not a trade-off for stronger similarity, as
both variants also score the lowest SS-R and SS-R$^\dagger$ of all
systems on every language. We attribute this behavior to the VQ
content bottleneck of Vevo2: as discussed in the related work of the
main text, such bottlenecks discard linguistic detail together with
speaker cues, and the loss is most severe on languages
underrepresented in training.

\begin{table}[t]
\centering
\small
\setlength{\tabcolsep}{3.5pt}
\begin{tabular}{@{}ll cc cc@{}}
\toprule
& & \multicolumn{2}{c}{en} & \multicolumn{2}{c}{zh} \\
\cmidrule(lr){3-4} \cmidrule(lr){5-6}
Encoder & Data & WER (\%)$\downarrow$ & SS-R$\uparrow$ & WER (\%)$\downarrow$ & SS-R$\uparrow$ \\
\midrule
\multirow{2}{*}{HuBERT-Base}  & en   & \textbf{2.83} & \textbf{0.662} & 3.63 & 0.767 \\
                              & full & 3.14 & 0.655 & \textbf{3.59} & \textbf{0.778} \\
\midrule
\multirow{2}{*}{HuBERT-Large} & en   & \textbf{2.50} & 0.669 & 2.94 & 0.776 \\
                              & full & 2.59 & \textbf{0.671} & \textbf{2.54} & \textbf{0.780} \\
\bottomrule
\end{tabular}
\caption{Effect of training-language coverage on SEED-TTS-Eval for the two LAST variants. Data denotes the training data: the English subset of Emilia (en) or the full corpus (full). Chinese is unseen for the en-trained models and seen for the full-Emilia models. Bold marks the better result within each encoder.}
\label{tab:supp_multitrain_seed}
\end{table}

\begin{table*}[t]
\centering
\small
\begin{tabular}{lll cccccccc}
\toprule
System & Data & Metric & de & es & fr & it & ja & ko & ru & Avg \\
\midrule
\multirow{6}{*}{LAST (HuBERT-Base)}  & \multirow{3}{*}{en}          & WER (\%)$\downarrow$          & 5.78 & \textbf{5.17} & 8.72 & \textbf{5.46} & 9.43 & 7.16 & 6.83 & 6.93 \\
                                     &                              & SS-R$\uparrow$           & 0.714 & \textbf{0.689} & 0.696 & \textbf{0.699} & 0.722 & 0.765 & 0.746 & 0.710 \\
                                     &                              & SS-R$^\dagger$$\uparrow$ & \textbf{0.758} & \textbf{0.726} & \textbf{0.726} & \textbf{0.744} & \textbf{0.737} & 0.773 & \textbf{0.758} & \textbf{0.746} \\
\cmidrule(lr){2-11}
                                     & \multirow{3}{*}{full} & WER (\%)$\downarrow$          & \textbf{5.64} & 5.52 & \textbf{7.39} & 5.73 & \textbf{8.96} & \textbf{5.81} & \textbf{6.42} & \textbf{6.50} \\
                                     &                              & SS-R$\uparrow$           & \textbf{0.718} & 0.687 & \textbf{0.700} & 0.698 & \textbf{0.724} & \textbf{0.773} & \textbf{0.750} & \textbf{0.721} \\
                                     &                              & SS-R$^\dagger$$\uparrow$ & \textbf{0.758} & 0.724 & 0.724 & 0.740 & \textbf{0.737} & \textbf{0.778} & \textbf{0.758} & \textbf{0.746} \\
\midrule
\multirow{6}{*}{LAST (HuBERT-Large)} & \multirow{3}{*}{en}          & WER (\%)$\downarrow$          & 4.53 & \textbf{3.30} & 5.64 & \textbf{3.58} & \textbf{6.85} & 5.79 & 5.13 & 4.97 \\
                                     &                              & SS-R$\uparrow$           & 0.725 & 0.707 & 0.712 & 0.718 & 0.729 & 0.772 & 0.755 & 0.731 \\
                                     &                              & SS-R$^\dagger$$\uparrow$ & 0.760 & 0.738 & 0.733 & 0.755 & 0.739 & 0.776 & 0.765 & 0.752 \\
\cmidrule(lr){2-11}
                                     & \multirow{3}{*}{full} & WER (\%)$\downarrow$          & \textbf{4.51} & 3.92 & \textbf{4.00} & 3.79 & 7.81 & \textbf{4.94} & \textbf{4.70} & \textbf{4.81} \\
                                     &                              & SS-R$\uparrow$           & \textbf{0.733} & \textbf{0.715} & \textbf{0.720} & \textbf{0.719} & \textbf{0.735} & \textbf{0.779} & \textbf{0.762} & \textbf{0.738} \\
                                     &                              & SS-R$^\dagger$$\uparrow$ & \textbf{0.766} & \textbf{0.743} & \textbf{0.739} & \textbf{0.757} & \textbf{0.744} & \textbf{0.777} & \textbf{0.768} & \textbf{0.756} \\
\bottomrule
\end{tabular}
\caption{Effect of training-language coverage on the multilingual test set. SS-R is computed with the WavLM-based verification model and SS-R$^\dagger$ with ERes2Net. All seven languages are unseen for the en-trained models; the full Emilia corpus covers de, fr, ja, and ko, while es, it, and ru remain unseen in both settings. Bold marks the better result between training sets within each model.}
\label{tab:supp_multitrain_multi}
\end{table*}

\subsection{C.2 Comparison Across All Content Encoders}

Table~\ref{tab:supp_encoders} reports the paradigm-and-encoder study
on SEED-TTS-Eval over six content encoders: HuBERT-Base, HuBERT-Large,
ContentVec, WavLM-Base, WavLM-Base+, and WavLM-Large. The conclusions
of the main text hold for every encoder: w/ LAST lowers SS-S and
raises SS-R over w/o LAST in all twelve configurations, and Zero-VC,
while suppressing SS-S most aggressively, degrades Chinese WER in
every configuration (16.71\% to 132.49\%), confirming that the
overfitting induced by paired supervision is not specific to a
particular representation. The size of the gain tracks how much
speaker information the encoder leaks: HuBERT-Base and WavLM-Large,
whose w/o LAST baselines show the highest SS-S (above 0.44 on
English), gain around 0.18 SS-R under the GAN paradigm, whereas
ContentVec, which already suppresses speaker information in its
features, starts from the lowest SS-S and gains the least (0.04 to
0.06), yet still improves consistently.

\begin{table*}[t]
\centering
\small
\begin{tabular}{ll cccc cccc}
\toprule
& & \multicolumn{4}{c}{EER (\%)} & \multicolumn{4}{c}{WER (\%)$\downarrow$} \\
\cmidrule(lr){3-6} \cmidrule(lr){7-10}
\multicolumn{2}{c}{Method} & en & de & fr & es & en & de & fr & es \\
\midrule
\multicolumn{2}{c}{Original speech} & 1.6  & 1.0  & 1.4  & 1.6  & 5.2 & 5.7  & 6.0  & 4.2 \\
\midrule
\multirow{2}{*}{HuBERT-Large} & w/o LAST & 13.8 & 21.6 & 21.6 & 20.7 & 5.9 & \textbf{7.0}  & \textbf{7.6}  & 4.9 \\
                              & w/ LAST  & \textbf{34.4} & \textbf{35.8} & \textbf{34.7} & \textbf{34.6} & \textbf{5.8} & 7.5  & 8.2  & \textbf{4.7} \\
\cmidrule(lr){1-10}
\multirow{2}{*}{ContentVec}   & w/o LAST & 41.7 & 41.3 & 41.7 & \textbf{48.7} & \textbf{6.7} & \textbf{8.8}  & \textbf{10.3} & \textbf{5.4} \\
                              & w/ LAST  & \textbf{44.6} & \textbf{47.3} & \textbf{45.0} & 45.2 & 7.3 & 10.3 & 12.8 & 6.1 \\
\bottomrule
\end{tabular}
\caption{Multilingual anonymization results using VPC 2026 Track~2 data and the VPC 2024 semi-informed attacker. All models use the GAN instantiation trained only on English, so de, fr, and es are unseen. EER and WER are averaged over the dev and test partitions. Bold marks the better result within each encoder.}
\label{tab:supp_multilingual_sa}
\end{table*}

\subsection{C.3 Complete VPC 2024 Results}

The main text reports EER and WER under VPC 2024 aggregated over
genders and, in Table~\ref{tab:generality}, over partitions.
Table~\ref{tab:supp_vpc_full} provides the full breakdown for the
models of Table~\ref{tab:supp_encoders}: EER on the female and male
trials of the dev and test partitions, the WER of anonymized speech,
and SER performance in UAR. Since emotion preservation is not a design
objective of LAST, the SER results are reported here for completeness.

\subsection{C.4 Training on Data Beyond English}

All results in the main text come from models trained on the English
subset of Emilia. To examine how training-language coverage affects
LAST, we train the configuration used in the comparison with
state-of-the-art systems on the full Emilia corpus, for both the
HuBERT-Base and HuBERT-Large variants.
Table~\ref{tab:supp_multitrain_seed} reports the results on
SEED-TTS-Eval and Table~\ref{tab:supp_multitrain_multi} on the
multilingual test set. Expanding the training languages yields only
marginal gains in SS-R and modestly lowers WER on most unseen
languages, while
English WER remains comparable. The clearest change, however, is
perceptual rather than metric: the
mild non-native accent observed under English-only training is
alleviated on the languages covered by Emilia. 
We attribute the limited
metric improvement to the frozen pretrained components: since only
the decoder is updated during multilingual training, the model cannot
fully exploit the additional language coverage. These results confirm
that LAST already achieves strong generalization to unseen languages
with English-only training.

\subsection{C.5 Multilingual Anonymization Results}
Table~\ref{tab:supp_multilingual_sa} reports the multilingual anonymization results. On original speech, the per-language attacker achieves EERs of 1.0--1.6\%, confirming that it reliably identifies speakers across all languages. Despite English-only training, both LAST variants preserve strong privacy across English and every unseen language alike: with HuBERT-Large, LAST raises EER by 13.1 to 20.6 points over its w/o LAST counterpart (to 34.4--35.8\%) while keeping WER within 2.2 points of original speech (4.7--8.2\% vs.\ 4.2--6.0\%); with ContentVec, LAST maintains EER near the 50\% chance level throughout (44.6--47.3\%). As in Table~\ref{tab:vpc}, the two encoders realize complementary operating points on the privacy--utility trade-off: HuBERT-Large favors intelligibility, whereas ContentVec favors privacy. Even without LAST, ContentVec already approaches chance-level EER (41.3--48.7\%), yet LAST still improves EER on three of the four languages. Furthermore, across our evaluated models and languages, source-speaker similarity SS-S computed on the anonymized utterances correlates strongly with the retrained attacker EER (Pearson $r = -0.97$), corroborating that the SS-S reductions reported in Table~\ref{tab:generality} reflect genuine privacy gains on unseen languages.
    
\section{D. Complete Ablation Studies}

\subsection{D.1 Rotation Angle}

\begin{figure}[t]
\centering
\includegraphics[width=\columnwidth]{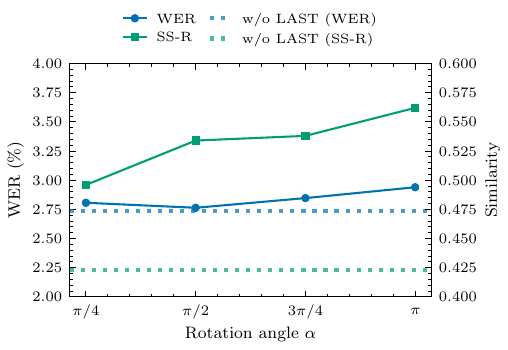}
\caption{Effect of the rotation angle $\alpha$ used during training, evaluated on the English test set of SEED-TTS-Eval. Dotted horizontal lines denote the w/o LAST baseline.}
\label{fig:supp_angle}
\end{figure}

Figure~\ref{fig:supp_angle} varies the training angle $\alpha$ of
$\mathcal{T}_\alpha$; as in all ablations of this section except
Appendix~D.6, the reported metrics evaluate the conversion outputs of
the final trained models. Even the smallest angle $\pi/4$ lifts SS-R
from the w/o LAST baseline of 0.423 to 0.496, and SS-R grows
monotonically with $\alpha$, reaching 0.562 at $\pi$, while WER stays
within 0.21 points of the 2.73\% baseline across the sweep. The
monotonic similarity gain at essentially unchanged intelligibility
supports instantiating the training transformation as
$\mathcal{T}_\pi$; Appendix~D.6 traces this trend back to the
intermediate audio, whose source similarity approaches zero as
$\alpha$ grows toward $\pi$.

We also evaluate replacing $\mathcal{T}_\pi$ during training with a
randomly sampled real speaker embedding (e.g., as in
SelfVC~\cite{neekhara2024selfvc}), and find that it yields nearly
identical performance to $\alpha = \pi/2$ and trails $\alpha = \pi$;
we therefore do not present its results separately. This agreement
follows directly from the geometry of the speaker embedding space: a
well-trained speaker verification encoder maps distinct speakers toward
orthogonality; empirically, two random speakers form an average angle
of approximately $81^\circ$, close to $\pi/2$. Substituting a random
speaker embedding thus corresponds to an effective rotation near
$\pi/2$ and provides weaker source-timbre suppression than the
reflection $\mathcal{T}_\pi$.

\subsection{D.2 Denoising Steps in Self-Anonymization}

\begin{figure}[t]
\centering
\includegraphics[width=\columnwidth]{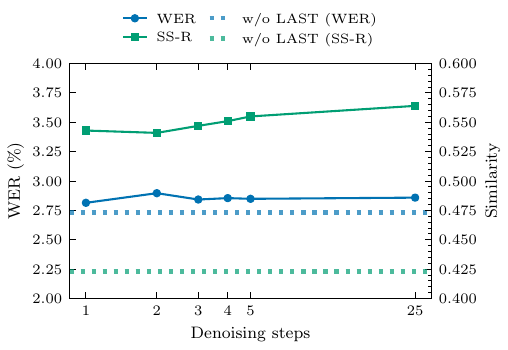}
\caption{Effect of the number of denoising steps used to synthesize the source-dissimilar rendition, evaluated on the English test set of SEED-TTS-Eval. Dotted horizontal lines denote the w/o LAST baseline, and the horizontal axis is on a logarithmic scale.}
\label{fig:supp_steps}
\end{figure}

Figure~\ref{fig:supp_steps} varies the number of denoising steps used
to synthesize the source-dissimilar rendition when training the
diffusion-based model; the reported metrics again evaluate the final
trained models. SS-R rises from 0.543 with a single step to 0.551
with four steps and 0.564 with the full 25-step schedule---96\%,
98\%, and 100\% of the latter, respectively---all far above the w/o
LAST baseline of 0.423, while WER varies only between 2.82\% and
2.90\%, marginally above the 2.73\% baseline. Since the cost of
self-anonymization grows linearly with the step count, we adopt four
steps by default, retaining nearly the full benefit at a fraction of
the overhead.

\begin{table}[t]
\centering
\small
\setlength{\tabcolsep}{4.0pt}
\begin{tabular}{ll cc cc}
\toprule
& & \multicolumn{2}{c}{en} & \multicolumn{2}{c}{zh} \\
\cmidrule(lr){3-4} \cmidrule(lr){5-6}
Paradigm & Mixing & WER (\%)$\downarrow$ & SS-R$\uparrow$ & WER (\%)$\downarrow$ & SS-R$\uparrow$ \\
\midrule
\multirow{2}{*}{GAN}       & $\times$   & 2.85 & 0.499 & 3.76 & 0.514 \\
                           & \checkmark & \textbf{2.83} & \textbf{0.503} & \textbf{3.67} & \textbf{0.516} \\
\midrule
\multirow{2}{*}{Diffusion} & $\times$   & 4.74 & \textbf{0.547} & 9.52 & \textbf{0.670} \\
                           & \checkmark & \textbf{3.48} & 0.538 & \textbf{4.55} & 0.669 \\
\bottomrule
\end{tabular}
\caption{Effect of mixing plain reconstruction steps during self-anonymization training, evaluated on SEED-TTS-Eval. Bold marks the better result within each paradigm.}
\label{tab:supp_mixing}
\end{table}

\begin{figure}[t]
\centering
\includegraphics[width=\columnwidth]{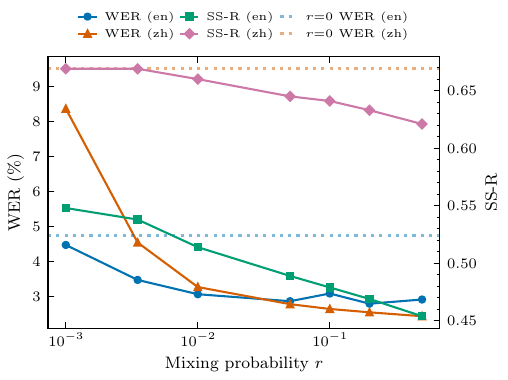}
\caption{Sweep over the mixing probability $r$ for the diffusion-based
model, evaluated on both languages of SEED-TTS-Eval. Dotted horizontal
lines denote the $r{=}0$ baseline (no mixing). The horizontal axis is
on a logarithmic scale.}
\label{fig:supp_mixing}
\end{figure}

\subsection{D.3 Mixing Plain Reconstruction}

Table~\ref{tab:supp_mixing} compares training with and without the
mixing mechanism for both paradigms.
The GAN-based model is essentially unaffected, whereas for the diffusion-based model mixing reduces the Chinese WER from 9.52\% to 4.55\%. This pattern indicates that artifacts accumulated in model-generated speech harm the unseen language most, and that GAN-based training is considerably more robust to the quality of its intermediate audio than diffusion-based training.

Figure~\ref{fig:supp_mixing} further sweeps the mixing probability $r$
for the diffusion-based model on both languages of SEED-TTS-Eval.
Below the default, mixing is too rare to help: $r = 0.001$ leaves the
Chinese WER at 8.38\%, close to the 9.52\% of no mixing. A small
mixing probability ($r = 0.0035$, the default) already reduces the
Chinese WER to 4.55\%, more than halving the degradation on the unseen
language, while SS-R remains virtually unchanged (0.538 on English,
0.669 on Chinese). As $r$ increases further, WER on both languages
continues to decrease, approaching the plain-reconstruction level
(2.44\% Chinese WER at $r = 0.5$), but SS-R drops steadily (to 0.454
on English), forfeiting most of the similarity gain of LAST and
reflecting the gradual shift from speaker-transformation training back
toward plain reconstruction. The default value $r = 0.0035$ thus
strikes a favorable balance.

\begin{table}[t]
\centering
\small
\setlength{\tabcolsep}{3.2pt}
\begin{tabular}{@{}l ccc ccc@{}}
\toprule
& \multicolumn{3}{c}{en} & \multicolumn{3}{c}{zh} \\
\cmidrule(lr){2-4} \cmidrule(lr){5-7}
Prompt & WER (\%)$\downarrow$ & SS-R$\uparrow$ & FPC$\uparrow$ & WER (\%)$\downarrow$ & SS-R$\uparrow$ & FPC$\uparrow$ \\
\midrule
None   & \textbf{2.57} & 0.301 & \textbf{0.694} & \textbf{4.79} & 0.383 & 0.711 \\
Mel    & 2.77 & 0.405 & 0.679 & 5.65 & 0.502 & \textbf{0.725} \\
WavLM  & 2.78 & \textbf{0.471} & 0.660 & 5.43 & \textbf{0.572} & 0.723 \\
\bottomrule
\end{tabular}
\caption{Effect of the timbre prompt type for the diffusion-based model, evaluated on SEED-TTS-Eval. Bold marks the best result.}
\label{tab:supp_prompt}
\end{table}

\subsection{D.4 Timbre Prompt}

Table~\ref{tab:supp_prompt} compares the diffusion-based model trained
with the conventional mel-spectrogram prompt, the proposed WavLM
prompt, and no prompt.
Removing the prompt yields marginally lower WER but collapses SS-R on both languages, confirming that the prompt carries speaker information the embedding alone does not provide. The WavLM prompt is comparable to the mel prompt in WER and FPC while clearly surpassing it in SS-R, from 0.405 to 0.471 on English and from 0.502 to 0.572 on Chinese, confirming that the substitution required by self-anonymization training does not compromise in-context learning.

\begin{figure}[t]
\centering
\includegraphics[width=\columnwidth]{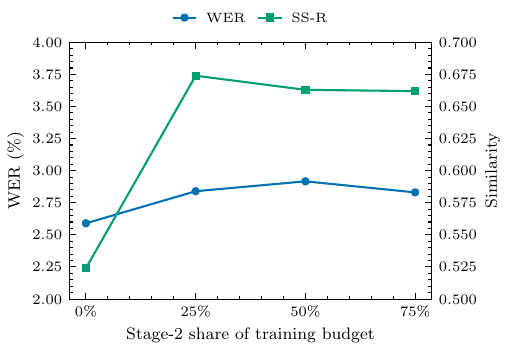}
\caption{Effect of dividing a fixed training budget between the two stages, evaluated on the English test set of SEED-TTS-Eval. The horizontal axis is the share of the budget allocated to the second stage.}
\label{fig:supp_budget}
\end{figure}

\subsection{D.5 Training Budget Allocation}

Figure~\ref{fig:supp_budget} divides a fixed total training budget
between the two stages, varying the share allocated to the second
stage from 0\%, which reduces to plain reconstruction training for
the entire budget, to 75\%. Allocating 25\% of the budget to the
second stage already raises SS-R from 0.524 to 0.674, and larger
shares leave it essentially unchanged (0.663 at 50\% and 0.662 at
75\%), while WER varies only between 2.59\% and 2.92\% across all
splits. The benefit of LAST is therefore realized with a moderate
second-stage share and is insensitive to the exact allocation,
requiring no careful tuning of the split.

\begin{figure}[t]
\centering
\includegraphics[width=\columnwidth]{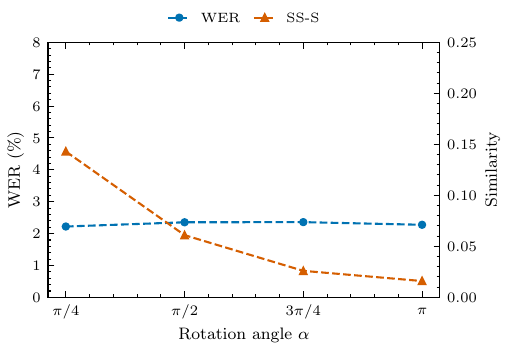}
\caption{WER and SS-S of the intermediate self-anonymized audio
produced by the GAN-based instantiation after stage-2 training,
across rotation angles, evaluated on the English test set of
SEED-TTS-Eval.}
\label{fig:supp_anon_angle}
\end{figure}

\subsection{D.6 Characterizing the Intermediate Self-Anonymized Audio}

Unlike Appendices~D.1 and~D.2, which evaluate the conversion outputs
of the final trained models, this section measures the intermediate
self-anonymized audio itself, i.e., the source-dissimilar rendition
consumed by the recovery step during training, to provide a heuristic
understanding of the trends in Figures~\ref{fig:supp_angle}
and~\ref{fig:supp_steps}. Figure~\ref{fig:supp_anon_angle} reports
the WER and SS-S of the renditions produced by the GAN-based
instantiation after stage-2 training: SS-S falls from 0.143 at
$\pi/4$ to 0.061 at $\pi/2$ and 0.016 at $\pi$, while WER stays
between 2.2\% and 2.4\% throughout. Larger angles thus strengthen the
pressure to suppress source timbre without sacrificing the
intelligibility of the rendition, explaining why the final-model SS-R
in Figure~\ref{fig:supp_angle} keeps improving toward $\pi$.

\begin{figure}[t!]
\centering
\includegraphics[width=\columnwidth]{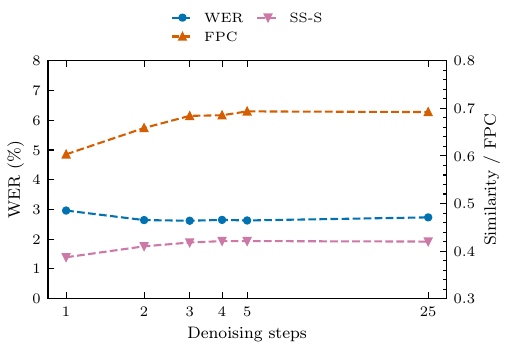}
\caption{WER, SS-S, and FPC of the intermediate self-anonymized audio
produced by the stage-1 diffusion-based model across denoising step
counts (CFG${}=0.7$), evaluated on the English test set of
SEED-TTS-Eval. The horizontal axis is on a logarithmic scale.}
\label{fig:supp_anon_steps}
\end{figure}

Figure~\ref{fig:supp_anon_steps} turns to the diffusion-based
instantiation and characterizes the renditions produced by the
stage-1 model, i.e., the model state that generates them at the onset
of stage 2, across denoising step counts with a classifier-free
guidance (CFG)~\cite{ho2022classifier} scale of 0.7, the value used during training. Even a
single step yields intelligible audio (WER 2.96\%), and FPC saturates
by about four steps (0.686 vs.\ 0.692 at 25 steps), consistent with
the four-step default adopted in Appendix~D.2. SS-S varies only
mildly with the step count (0.39--0.42); its much higher level than
in Figure~\ref{fig:supp_anon_angle} reflects the different model
states: the stage-1 model has not yet learned to respond strongly to
transformed speaker conditions, and it is precisely stage-2 training
that sharpens this response, consistent with the role of the recovery
objective discussed in the main text.

\begin{figure}[t]
\centering
\includegraphics[width=\columnwidth]{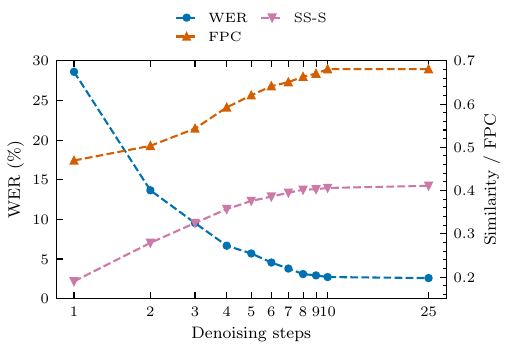}
\caption{Same as Figure~\ref{fig:supp_anon_steps} but with
CFG${}=2.0$. Roughly ten steps are needed before WER and FPC converge
to the level that CFG${}=0.7$ reaches within four steps.}
\label{fig:supp_anon_steps_cfg2}
\end{figure}

The CFG scale determines how many denoising steps self-anonymization
requires. Figure~\ref{fig:supp_anon_steps_cfg2} repeats the sweep
with a CFG scale of 2.0: a single step now produces unusable audio
(WER 28.6\%), and roughly ten steps are needed before WER and FPC
converge to the level that CFG 0.7 reaches within four steps (WER
2.73\% vs.\ 2.65\% and FPC 0.681 vs.\ 0.686, at ten and four steps,
respectively), with the converged SS-S marginally lower (0.411 vs.\
0.420 at 25 steps). Since the rendition only needs to be intelligible
and source-dissimilar, the marginally stronger suppression does not
justify more than doubling the synthesis cost, and we set CFG to 0.7
with four steps during training. At inference, where the standard
25-step schedule is used, we keep the common setting of CFG 2.0,
which strengthens adherence to the speaker condition.

\end{document}